# The AKT1-MMP9 self-reinforcing pathological loop in neurological Long COVID

Suvojit Hazra[1,2], Nilkanta Chakrabarti[1,2,*]

[1]CPEPA-UGC Centre for “Electrophysiological and Neuro-imaging Studies including Mathematical Modeling”, University of Calcutta, Kolkata, India, 700009

[2]Department of Physiology, University of Calcutta, Kolkata, India, 700009

[*]Correspondence: ncphysiolcu@gmail.com

# Abstract

Long COVID (LC) is a multisystem syndrome characterized by persistent fatigue, neurocognitive dysfunction and neurovascular changes following SARS-CoV-2 infection, yet its precise molecular mechanisms remain unclear. This review proposes a literature-derived reciprocal AKT1–MMP9 network wherein intracellular AKT1 functions as a central signaling hub and extracellular MMP9 as its principal proteolytic effector. This network may integrate four interconnected pathological processes, viz. neuroinflammation and immune dysregulation, impaired autophagy and mitophagy, mitochondrial dysfunction with metabolic and bioenergetic failure associated with regional cerebral hypometabolism and neurovascular dysfunction involving extracellular matrix remodeling and blood-brain barrier impairment. Host factors, sex-specific endocrine signaling, neurotrophin imbalance and extracellular vesicle-mediated cargo transport may further modulate these processes, although much of the supporting evidence derives from non-CNS and non-COVID models. Further, our *in silico* analysis of a public PBMC transcriptomic dataset from individuals with LC-associated cognitive impairment reveals a stepwise pattern linking AKT1-associated signaling through inflammation to BBB/matrix-related pathways, providing preliminary and hypothesis-generating peripheral support for the proposed AKT1–MMP9 axis in neuropathology. Finally, the literature indicates that targeted AKT1–MMP9 axis modulation using selective small-molecule inhibitors, repurposed therapeutics, dietary and metabolic interventions, and extracellular vesicle-directed strategies may provide a rational multi-targeted approach for mitigating LC-associated neuropathology.

# 1. Introduction

This review delineates how systemic post-viral immune overactivation and its pathophysiological consequences may contribute to a self-reinforcing network of multisystem neuropathology, providing a rationale for biomarker-guided and multimodal therapeutic strategies. A comprehensive list of all molecular abbreviations and their full biochemical names is provided in **Table 1** to facilitate interpretation of the conceptual framework.

## 1.1. Long COVID: Epidemiology, clinical phenotype, and neuropathological risk landscape

Neurological long-COVID (LC) is a post-acute SARS-CoV-2 infection with multisystem condition affecting 16–20% of the global population, clinically characterized by chronic fatigue, neurocognitive impairment, and sleep disturbances (Möller et al. 2023; Parums 2024; Hou et al. 2025; Meyer et al. 2026). Risk of LC includes female sex, comorbidities, and genetic polymorphisms of the viral host membrane receptor ACE2 and the spike-priming protease TMPRSS2 (Slama Schwok and Henri 2024; Popa et al. 2025; Hou et al. 2025; Moen et al. 2025). ACE2 is expressed across major neurovascular gateways, cortical and subcortical structures with sensory hubs and limbic memory networks in brain (Kononova et al. 2025). Neuroimaging links LC to cortical thinning, white matter lesions, cerebral hypometabolism, and increased neurodegeneration risk (Talkington et al. 2024; Popa et al. 2025).

## 1.2. SARS-CoV-2–mediated blood–brain barrier disruption, neuroinflammation, and immune dysregulation in LC

SARS-CoV-2 spike protein disrupts the blood–brain barrier (BBB) through cytoskeletal-regulating endothelial GTPase (RhoA), vesicle-transporting membrane protein (caveolin-1), and vascular matrix-degrading protease (MMP9) pathways, driving fibrin microclotting, hypoperfusion, complement activation and immune infiltration (Zhang et al. 2021; DeOre et al. 2021; Trevino et al. 2024; Moen et al. 2025; Aid et al. 2026). Ongoing TLR4 activation on mast cell and microglia releases cytokines that drive inflammatory signaling (IL-6, IFN-JAK-STAT), ultimately suppressing antiviral $CD8^{+}$ T-cells through receptor (PD-1) and downstream kinase (AKT/GSK3β) dysregulation (Theoharides and Kempuraj 2023; Song et al. 2024; Aid et al. 2026). Viral nucleoproteins cause mitochondrial oxidative stress and disrupt gut–brain neuropeptides, which further contribute to cognitive and autonomic problems (Slama Schwok and Henri 2024). Extracellular vesicles (EVs) and exosomes carry viral material, ACE2, and transcription factor (NF-κB), spreading neuroinflammation across the BBB (Chang et al. 2024). Systemic biomarkers related to inflammatory responses (CRP), epithelial/organelle stress indicators (KRT19, LAMP3, CKAP4), and CNS structural proteins (GFAP, NfL) suggest that CNS injury in LC is mainly functional rather than structural (Lai et al. 2023; Boesl et al. 2024; Gutman et al. 2024; Meyer et al. 2026; Wunderle et al. 2026).

## 1.3. AKT1 as a convergent neurological signaling hub in SARS-CoV-2–associated cognitive and inflammatory dysfunction

The intracellular serine/threonine kinase AKT1 acts as a central brain signaling hub integrating inflammatory, neurodegenerative, viral trafficking, and neuropsychiatric pathways in COVID-19 (Hazra et al. 2022). SARS-CoV-2 disrupts the AKT-mediated kinase axis (PI3K/AKT/mTOR), suppressing transcription-factor (HIF-1α)-driven autophagy to promote viral persistence while co-activating inflammatory transcription factor (NF-κB), kinase (MAPK), and cytokine (IL-6, JAK-STAT) pathways to drive neurovascular damage (Appelberg et al. 2020; Xia et al. 2020; Basile et al. 2022). Polymorphic variations in the AKT1 gene modulate COVID-19 severity (de Almeida et al. 2024), with aberrant intracellular AKT1-signaling persisting beyond 180 days post-infection (Aid et al. 2026). Therapeutic inhibition of intracellular kinase (AKT/PI3K/mTOR) and cytokine (JAK) pathways, especially when delivered using EVs, promises effective COVID-19 and LC management (Appelberg et al. 2020; Basile et al. 2022; Iranpanah et al. 2023; Chang et al. 2024; Aid et al. 2026).

## 1.4. MMP9 as a central immunoinflammatory effector in SARS-CoV-2 infection and LC Neuropathology

An imbalance in the plasmin–inhibitor (TIMP1) cascade upregulates MMP9, degrading tissues to drive TLR9-mediated cytokine TNF production in SARS-CoV infection (Hazra et al. 2020). Higher levels of serum MMP9 have been found in acute and long COVID patients (Kempuraj et al. 2024; Wolosowicz et al. 2025). Spike protein binds microglial surface receptors, including the ACE2 and TLR4, triggering the secretion of MMP9, pro-inflammatory cytokines (IL-1β/IL-6/CXCL8/TNF-α/IL-18), and calcium-binding astrocyte proteins (S100B) to induce downstream BBB disruption (Tsilioni and Theoharides 2023; Kempuraj et al. 2024). In LC, autoantibodies against MMP9 and targets in the vascular and CNS have also been reported (Proal and VanElzakker 2021). MMP9 selectively degrades basement membrane matrix (collagen IV), sparing tight-junction proteins (claudin-5, ZO-1, occludin). Under chronic cytokine signaling, its role shifts from normal synaptic remodeling to pathological BBB breakdown (Rempe et al. 2016; Qorri et al. 2018; Zhang et al. 2021; Wolosowicz et al. 2025; Barajas et al. 2026). MMP9 inhibitors (tetracycline-based/allosteric), monoclonal antibodies, and suppressors of upstream mTOR or transcription factors (NF-κB, AP-1) are potential treatments (Kempuraj et al. 2024; Mubarak et al. 2025; Wolosowicz et al. 2025).

### 1.5. MMP9-AKT bidirectional signaling axis in ECM remodeling and maladaptive proteolysis

Dysregulated MMP-9 drives sialidase (Neu-1) to form a tripartite complex with RTKs (TrkA, EGFR, insulin receptor) or TLRs, triggering receptor desialylation, activating downstream PI3K/AKT signaling and driving extracellular matrix remodeling. Adenosine-based GPCR-biased agonism may cause such MMP9-mediated action (Qorri et al. 2018). Conversely, AKT mediates TLR9-induced MMP9 transcription and sustains NF-κB/AP-1-dependent gelatinolytic activity, perpetuating maladaptive proteolysis across vascular and inflammatory disease contexts (Wolosowicz et al. 2025).

### 1.6. Rationale and objective

Collectively, current evidence suggests that reciprocal AKT1–MMP9 signaling where AKT1 may function as an intracellular signaling hub, and MMP9 may act as an extracellular proteolytic effector linking sustain inflammation, autophagy dysfunction, metabolic stress, ECM remodeling, and BBB injury. However, the CNS-specific relationship between AKT1 and MMP9 remains insufficiently defined. This review integrates mechanistic evidence with *in silico* analysis of publicly available clinical transcriptomic data from peripheral immune cells to evaluate the systemic plausibility of this AKT1–MMP9 axis in neurological LC and identify its potential therapeutic implications.

## 2. Mechanistic basis of AKT1–MMP9-driven neuropathology in LC

The structural and functional neuropathology of LC may involve a self-reinforcing network centred on reciprocal AKT1–MMP9 signaling, linking immune and mitochondrial dysfunction to metabolic exhaustion and neurovascular barrier disruption. A comprehensive flowchart in **Fig. 1** schematically depicts the proposed upstream and downstream molecular pathways underlying this complex crosstalk.

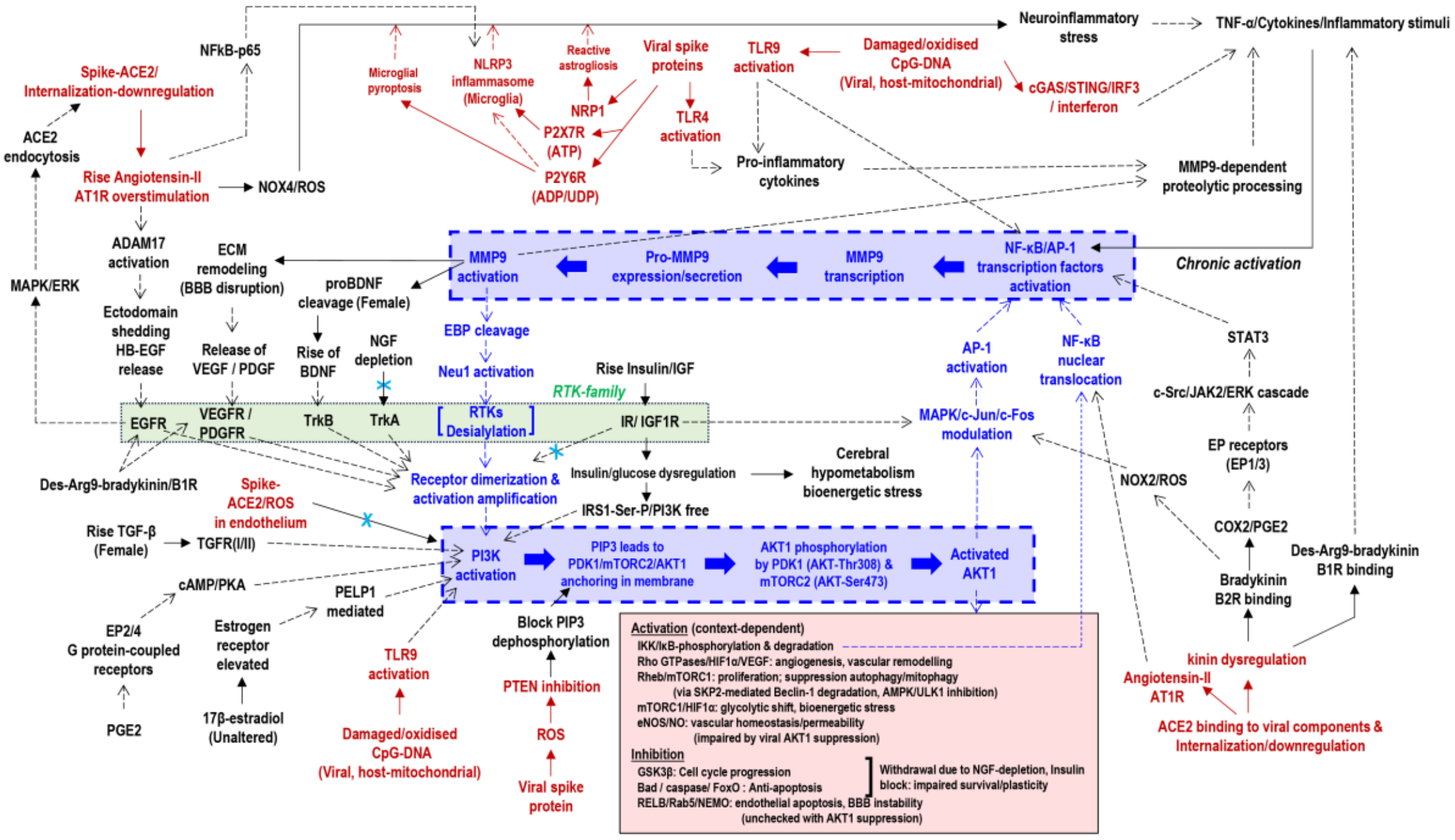

***Fig. 1. Proposed AKT1–MMP9 signaling network in neurological Long COVID (LC).*** *The separate signaling pathways of PI3K to AKT1 activation and NF-κB/AP-1 to MMP9 activation are presented in dashed boxes. The central reciprocal loop (blue-colored arrows, boxes and fonts) comprises MMP9/EBP/Neu1/RTK/PI3K and AKT1/NF-κB/AP-1/MMP9 signaling, providing a potential self-reinforcing circuit. SARS-CoV-2/LC upstream triggers and their responses (dark red-colored fonts) include Spike/ACE2-internalization/downregulation with angiotensin (Ang-II) increase and kinin/bradykinin dysregulation, Spike-associated ROS/PTEN-inhibition, inflammatory activation by Spike/TLR4 and by host/mitochondrial DNA damage with TLR9 and cGAS/STING*

*activation, glial/inflammasome responses by NRP1-associated reactive astrogliosis and purinergic (P2X7R, P2Y6R)-linked microglial pyroptosis with NLRP3-inflammasome activation. Multiple convergent pathways can contribute to activation of PI3K-AKT1 and NF-κB/AP-1–MMP9 signaling. The PI3K-AKT1 pathway may be activated by upstream triggers (Spike/ROS/PTEN-inhibition, TLR9) and other pathways including the RTK-family signaling module (green-colored box: EGFR, VEGFR/PDGFR, TrkB, TrkA, IR/IGF1R) with insulin/IGF signaling and insulin/glucose dysregulation, PGE2 and TGF-β signaling. The NF-κB/AP-1–MMP9 pathway may be activated directly by TLR9, indirectly by TLR4 and TLR9 through pro-inflammatory cytokines and by kinin/bradykinin and PGE2 pathways. Additional contextual modules, including sex hormone (estrogen receptor elevation-mediated) action and neurotrophic factor (NGF/BDNF) plasticity, may further modulate or sustain the AKT1–MMP9 network. AKT1-associated pathological outputs (listed in a light red-colored box) include altered metabolic/bioenergetic stress, autophagy/mitophagy failure, vascular remodeling/permeability changes and impaired survival/plasticity. Notably, AKT1 may play a dual role in modulating signaling and cellular responses during LC. The context-dependent effects include activation of mTORC1-linked and other downstream outputs, whereas withdrawal of AKT1-mediated suppression effects may leave GSK3β/Bad/FoxO-associated signaling effects unchecked. The tissue-specific effects are apparent in endothelium where viral Spike-ACE2/ROS-mediated PI3K blocking may impair eNOS/NO-dependent vascular homeostasis, while RELB/Rab5/NEMO-mediated endothelial apoptosis and BBB instability remain unchecked. MMP9-associated effects include ECM remodeling with BBB disruption, proBDNF cleavage and MMP9-dependent proteolytic processing linked to chronic inflammatory signaling with indirect feedback to NF-κB/AP-1 via TNF-α/cytokines. Solid arrows denote evidence from SARS-CoV-2/COVID-19/LC or closely relevant models. Dashed arrows denote mechanistic extrapolation/proposed relationships from non-COVID systems. The cyan-colored crosses (╳) indicate inhibitory or blocking interactions. “(Female)” marks findings reported in females.*

## 2.1. Neuroinflammatory mechanisms of LC neuropathology

### *2.1.1. Mitochondrial disruption and inflammasome ignition in neuroinflammation*

A self-sustaining viral-mitochondrial-immune network drives LC neuroinflammation. SARS-CoV-2 structural (spike, nucleocapsid) and accessory (ORF3a, ORF9b, NSP4/6) proteins disrupt mitochondrial structure and balance. They also weaken antioxidant defenses, triggering excess mitochondrial reactive oxygen species (mROS) and cytosolic release of mitochondrial-derived danger-signaling DAMPs (oxidized mtDNA, cardiolipin, cytochrome c). Concurrently, these host stress signals cooperate with viral-derived pathogen-signaling PAMPs to heavily activate the inflammasomes (NLRP3, AIM2). This cascade drives caspase-1-dependent maturation of cytokines (IL-1β, IL-18), ultimately causing gasdermin-D-mediated pyroptosis (inflammatory cell death) (Junqueira et al. 2022; Chen et al. 2023; Molnar et al. 2024; Szögi et al. 2024).

### *2.1.2. MAVS uncoupling and NF-κB preservation in neuroinflammatory imbalance*

SARS-CoV-2 reprograms the mitochondrial MAVS-signalosome pathway to block antiviral defense while keeping inflammation active. Normally, MAVS controls two main pathways. One pathway utilizes the mitochondrial-translocating adaptor protein (TRAF3) to recruit and activate the cytosolic activating kinase (TBK1), which phosphorylates the cytosolic-to-nuclear transcription factor (IRF3) to promote antiviral effector cytokine (IFN-I) production. The other involves TRAF6 and NF-κB to promote pro-inflammatory cytokines. SARS-CoV-2 targets the interferon pathway specifically. Non-structural protein (NSP13) blocks TBK1 phosphorylation. ORF9 uncouples the interaction between the outer mitochondrial receptor (TOM70) and cytosolic chaperone (HSP90), preventing TBK1 from activating IRF3. Membrane protein (M) prevents signalosome (TRAF3–TBK1–IRF3) assembly. ORF3 increases the tagging of the cell-surface interferon receptor (IFNAR1) for degradation. Meanwhile, the NF-κB pathway stays active on its own. Sustained and unchecked NF-κB activity, coupled with IFN-I pathway suppression, drives hyperinflammation and viral persistence (Chen et al. 2023). This effect is strengthened by the trapping of viral spike S1 and nucleocapsid proteins inside neuronal mitochondria and neural-derived EVs (Peluso et al. 2022).

### *2.1.3. PI3K–AKT–NF-κB/mTOR crosstalk in chronic neuroinflammation as a feed-forward amplifier*

The PI3K–AKT pathway modulates neuroinflammation via two distinct downstream axes. The NF-κB axis includes AKT-mediated activation of the kinase IKK, inducing degradation of the inhibitory protein IκBα, which promotes NF-κB nuclear translocation to upregulate pro-inflammatory cytokines (IL-6, CXCL1, CCL2), triggering microglial activation and BBB disruption. The mTOR axis includes the hyperactivation of mTORC1, driving neuroinflammation and cognitive decline, whereas mTORC2 cooperates with anti-inflammatory factors (IL-4, PI3Kδ) to promote neuroprotective M2a microglial polarization (Maziz et al. 2025). In hepatoma cells,

SARS-CoV-2 activates the PI3K/AKT/mTOR pathway, phosphorylating Akt, mTOR, translation controller (S6K1) and repressor (4E-BP1) while paradoxically suppressing HIF-1α, blocking Beclin-1-dependent autophagy to aid replication pathologically, the process pharmacologically reversed via AKT inhibition (Appelberg et al. 2020; Basile et al. 2022). These findings suggest AKT/NF-κB/mTOR-mediated feed-forward loop, boosts mTOR signaling and blocks autophagy to promote viral persistence and LC neuropathology (Appelberg et al. 2020; Basile et al. 2022).

#### *2.1.4. Peripheral monocyte reservoir and systemic antigenic persistence in neuroinflammation*

Peripheral fully differentiated non-classical ($CD16^+$) monocytes retain the SARS-CoV-2 S1 protein through Fc-gamma receptors, triggering incomplete viral replication and pyroptosis. This process creates a chronic antigen reservoir that recruits highly mobile lipid-transporting ($APOE^+$) and pro-inflammatory ($SPP1^+$) intermediate ($CD14^+/CD16^+$) monocytes, which cross the weakened BBB using the lysosomal protease (CTSB), causing ongoing neuroinflammation by releasing chemoattractant (CXCL12) and pro-inflammatory cytokine (IL-6) (Patterson et al. 2021; Junqueira et al. 2022; Ruiz et al. 2025).

#### *2.1.5. ACE2-mediated oxidative stress and purinergic/adenosine neuroinflammatory amplification with AKT1 convergence*

Spike-ACE2 binding drives ACE2 internalization, proinflammatory Ang-II accumulation and subsequent AT1R activation to induce enzyme NOX4-derived ROS production (Valenzuela et al. 2021; Pliss et al. 2022; Kononova et al. 2025), alongside co-receptor NRP1-dependent cortical astrocyte infection and reactive astrogliosis (Crunfli et al. 2022). Concurrently, membrane-bound protease ADAM17 cleaves growth factor HB-EGF to trigger receptor tyrosine kinase EGFR transactivation (Stepanova 2021). Downstream of EGFR signaling can diverge in two ways. Spike binding temporarily activates the downstream EGFR–CRAF–MEK1/2–ERK1/2 cascade to accelerate ACE2 endocytosis (Kononova et al. 2025). In parallel, EGFR autophosphorylation may recruit PI3K/PIP3-mediated AKT1 activation (El-Arif et al. 2022). While lipid phosphatase PTEN and protein tyrosine phosphatases normally restrain this pathway, spike-induced ROS inactivates them, locking AKT1 into sustained activation (De Melo et al. 2025). In LC, persistent ACE2 downregulation maintains an Ang-II/AT1R dominance and oxidative stress (Michalak et al. 2025), converging with elevated pro-inflammatory AT1 receptor autoantibodies, thereby perpetuating brain RAS dysregulation and neuroinflammation (Rodriguez-Perez et al. 2025).

Inflammatory amplification may involve both purinergic and AT1R-dependent pathways. Spike protein upregulates microglial purinergic P2X7/P2Y6 receptors and ecto-nucleotidases E-NTPDase1/2 to enhance ATP hydrolysis, driving UDP/P2Y6-mediated neuroinflammation and neuronal loss. Mechanistically, P2X7 provides a secondary signal for inflammasome NLRP3 activation and pro-inflammatory cytokines (IL-1β/IL-18) maturation (Alves et al. 2023), while P2Y6R–NLRP3 interaction may further amplify microglial inflammation (He et al. 2025). Independently, local brain RAS signaling through AT1R triggers NF-κB p65 nuclear translocation to upregulate the microglial NLRP3 inflammasome complex (Kononova et al. 2025).

ACE2 dysregulation may additionally compromise neurovascular homeostasis through kinin and endothelial mechanisms. ACE2 loss permits pathological accumulation of kinin metabolites (Des-Arg9)–bradykinin and Lys-(Des-Arg9)–bradykinin, driving excessive B1/B2-receptor signaling, leading to vascular leak and inflammation (Kononova et al. 2025; Pechanova and Paulis 2025). Simultaneously, endothelial cell-surface ecto-enzyme ADA1 diminishes protective adenosine signaling and elevates dipeptidyl peptidase CD26-dependent immune-cell adhesion (Jedrzejewska et al. 2023; Kawecka et al. 2025), bridging altered purinergic tone with post-COVID vascular inflammation, although it’s *in vivo* role requires further validation (Kawecka et al. 2025). Concurrently, physiological ACE2/Ang-(1–7)/Mas axis suppression reduces protective PI3K/Akt-dependent NOS signaling with NO bioavailability (Kononova et al. 2025; Pechanova and Paulis 2025), while Ang-II/AT1R activation promotes oxidative stress (Kononova et al. 2025; Pechanova and Paulis 2025) and eNOS uncoupling, driving BBB breakdown and a thrombo-inflammatory cerebrovascular state (Pechanova and Paulis 2025).

#### *2.1.6. MMP9-mediated integration of upstream pathways in neuroinflammation and tissue injury*

The PI3K/AKT/NF-κB pathway mediates injury-induced neuroinflammation in microglia, astrocytes, and infiltrating granule enzyme MPO-positive neutrophils. These cells are activated via monovalent cation channel (TRPM4) in traumatic brain injury and PI3Kγ in ischemic stroke. Both pathways converge on NF-κB to promote MMP9 and cytokine expression (Jin et al. 2019; Ma et al. 2023). Spike explicitly triggers microglial MMP9 release through TLR4 alongside pro-inflammatory cytokines (IL-1β, IL-6) and chemoattractant (CXCL8), making MMP9 a direct output of spike-mediated AKT1 activation (Kempuraj et al. 2024). Concurrently, JAK/STAT3-signaling drives brain MMP9 transcription, linking cytokine-driven neuroinflammatory signaling to matrix degradation and secondary tissue injury (Jain et al. 2021). Thus, MMP9 converges NF-κB, JAK/STAT3, and PI3K/AKT/mTOR pathways centred on AKT1 that link viral sensing to sustained neuroinflammatory and tissue-destructive responses.

### *2.1.7. Sex-specific modulation of the AKT1–MMP9 axis*

Female LC patients show lower testosterone, heightened inflammation, and severe systemic and cognitive deficits, with upregulated estrogen receptors (ESRs) despite unchanged circulating estradiol versus males (Shahbaz et al. 2025). Mechanistically, brain estrogen drives the coregulator scaffold (PELP1) to couple ESR1 with the cytosolic tyrosine kinase (Src) and lipid kinase regulatory subunit (PI3K-p85). This assembly effects protein kinase cascades viz. activates pro-survival ERK and Akt pathway, whereas suppresses pro-apoptotic JNK signaling to maintain neuroprotection and cognition (Thakkar et al. 2018). Thus, the PELP1-mediated ESR1/Src/PI3K cascade may activate survival pathways (ERK/Akt) and suppress apoptosis (JNK) to counteract inflammation and cognitive deficits in female LC patients.

LC exhibits NGF depletion linked to impaired neuroplasticity and stress-axis dysregulation in adolescents (Petrella et al. 2022) and adults (Lawrence et al. 2025). Adolescent females show elevated BDNF and TGF-β associated with increased respiratory/fibrotic risk (Petrella et al. 2022). Adults show elevated IL-10, reflecting persistent low-grade immune dysregulation associated with cognitive dysfunction (Lawrence et al. 2025). Mechanistically, neurotrophin-Trk signaling converges on PI3K/AKT1, promoting cell survival through BAD phosphorylation (Datta et al. 1997) and FoxO inhibition (Zhang et al. 2011) to suppress apoptosis, TrkB-Akt neuroprotection against hypoxic stress (Guo et al. 2012) and GSK3β-caspase regulation of stem cell survival (Romorini et al. 2016). NGF/TrkA signaling contributes to antibody production in convalescent COVID-19 (Usai et al. 2022). MMP9-mediated proBDNF-to-BDNF cleavage links to TrkB-AKT1 signaling and synaptic plasticity (Legutko et al. 2025). Thus, opposing low NGF/AKT1 versus high BDNF/MMP9/TrkB/AKT1 signaling in inflammation may coexist as dual, context-specific drivers of neuroplastic impairment in LC.

## **2.2. Autophagy dysregulation of LC neuropathology**

### *2.2.1. ROS-mediated AKT/mTOR/HIF-1 pathway suppression and early autophagy disruption*

The SARS-CoV-2 spike protein-induced ROS suppress the PI3K/AKT/mTOR kinase-linked HIF1 transcription factor axis (PI3K/AKT/mTOR/HIF1) pathway to provoke inflammatory autophagy and apoptosis (Li et al. 2021). Simultaneously, viral replication activates the kinase/ubiquitin-ligase AKT1/SKP2-axis, degrading autophagy initiator Beclin-1 via the proteasome. This process also suppresses the AMPK/ULK1 autophagy initiation kinase axis (Appelberg et al. 2020; Gassen et al. 2021; Hou et al. 2023). Together, these effects block autophagosome formation and drive viral replication.

### *2.2.2. Preserved autophagosome biogenesis with ORF7a-mediated blockade of autophagosome–lysosome fusion and flux arrest*

SARS-CoV-2 accessory protein ORF7a promotes apoptotic-protease caspase-3–mediated cleavage of vesicle-fusing membrane protein SNAP29, essential for autophagosome–lysosome fusion. This blocks autophagic flux (Hou et al. 2023). Upstream biogenesis remains structurally intact, evidenced by steady autophagosomal marker processing (LC3-II) and increased autophagy-priming enzyme (ATG4B) levels (Szögi et al. 2024). Consequently, cytoplasmic accumulation of a cargo receptor (p62) that binds ubiquitinated waste to membrane markers (LC3) signals a fusion-specific block, reflecting a selective flux arrest where autophagosome formation continues but lysosomal fusion fails (Hou et al. 2023).

### *2.2.3. Mitochondrial recycling failure and autophagic stress phenotype*

The reduced circulating cell-free mitochondrial DNA (ccf-mtDNA) levels confirm impaired mitophagy, defining an autophagic-stress-induced ‘recycling failure’ phenotype (Szögi et al. 2024). This imbalance shifts adaptive autophagy toward dysfunctional accumulation of damaged organelles and protein aggregates.

### *2.2.4. MMP9–mediated matrix remodeling and autophagy dysregulation as convergent drivers of neuronal vulnerability*

MMP9-mediated ECM remodeling and inflammasome activation independently cause neuronal vulnerability. Neuroinflammation primes the NF-κB/NLRP3 axis, reducing perineuronal nets (PNN) during development (Tarakcioglu et al. 2025). Healthy aging alters PNN region-specifically. Hippocampal circuits exhibit PNN accumulation, microglial activation, and memory deficits. Striatal circuits maintain PNN homeostasis despite increased microgliosis (Colon et al. 2025). Upregulated MMP9 in activated microglia and astrocytes phagocytoses PNN around α-motor neurons, triggering 3-nitrotyrosine protein oxidation that renders neuronal death in ALS model mice (Cheung et al. 2024). Peripherally, MMP9 regulates NLRP3-dependent IL-1β release and neutrophil extracellular trap (NET) formation, highlighting its role as a systemic inflammasome regulator (Leal et al. 2025). MMP9-mediated synaptic-ECM proteolysis also remodels dendritic spines, altering synaptic plasticity (Stawarski et al. 2014).

## 2.3. Metabolic Dysfunction of LC Neuropathology

### *2.3.1. Functional neuroimaging and metabolic injury*

Multimodal functional imaging validates LC-associated metabolic/energy depletion in brain, evidenced by limbic, subcortical and brainstem hypometabolism (Guedj et al. 2021), neocortical frontoparietal metabolic dysfunction and residual grey-matter hypometabolism (Blazhenets et al. 2021), reduced dorsal anterior cingulate total choline (Godlewska et al. 2025), and bilateral cortical slowing with altered background rhythms/electrical-strength/network regulation, disrupting brain communication (Talkington et al. 2024). Biochemical/clinical evidence, including reduced oxidative flux and delayed phosphocreatine recovery (Santos et al. 2026), alongside impaired ATP resynthesis, glycolytic shift and glutathione suppression (Chen et al. 2025), supports neuro-metabolic injury. Structural imaging reveals grey-matter thinning, white-matter hyperintensities, persistent microhemorrhages, blunted cerebrovascular reactivity, and reduced microvascular flow, indicating ongoing microvascular remodeling, endothelial dysfunction, and cerebral hypoperfusion (Talkington et al. 2024).

Metabolically, LC exhibits increased glucose, insulin, insulin resistance, CRP-mediated inflammation, PGE2-mediated pro-inflammatory signaling, PAI-1-mediated hypofibrinolysis, galanin/GALR1-mediated neuroendocrine signaling, S100B-mediated BBB/astroglial injury and NSE-mediated neuronal injury, with reduced insulin sensitivity, linking metabolic and inflammatory dysregulation to neurovascular/neuronal injury, cerebral hypometabolism, and fatigue, anxiety and depression (Al Masoodi et al. 2025). Persistent COX2-induced PGE2 signaling through EP receptors, reinforced by Ang-II, acetylcholine and cytokines, promotes resistance to insulin, leptin, AVP, dopamine and serotonin, potentially explaining LC-associated metabolic, autonomic, affective and fatigue symptoms (Ramer and Van Montfrans 2026). Mechanistically, PGE2 induces MMP9 via its membrane receptor EP2/4-mediated cAMP-PKA/PI3K-ERK-AP1-signaling in dendritic cells (Yen et al. 2011) and via peptide/receptor (bradykinin/B2R)-triggered COX-2/PGE2-EP-mediated c-Src/JAK2-ERK/STAT3-signaling in astrocytes (Lee et al. 2020), converging on a PGE2-MMP9 axis linking inflammation to BBB injury in LC.

### *2.3.2. Impaired mitophagy and mitochondrial dynamics*

#### *2.3.2.1. Dysregulated mitochondrial dynamics (fusion–fission imbalance)*

Viral accessory protein ORF9b interacts with mitochondrial outer-membrane receptor/adaptor TOM70, degrading fission GTPase DRP1 to suppress mitochondrial fission (Chen et al. 2023; Refrigeri et al. 2025). Attenuated mTORC1 kinase downregulates fission protein MTFP1, activating pro-inflammatory transcription factor NF-κB and inhibitory ubiquitin ligase adaptor SOCS6 to further restrict fission. Consequently, altered outer-membrane GTPase MFN2 drives fusion dominance, generating hyperfused mitochondria that resist clearance and disrupt antiviral MAVS-TRAF3/TRAF6-signalosome assembly (Chen et al. 2023; Szögi et al. 2024; Refrigeri et al. 2025). Viral spike protein elevates ROS and downregulates survival-associated PI3K/AKT/mTOR-kinase signaling (Li et al. 2021). Envelope (M) protein binds mitochondrial MAVS, blocking interferon-inducing cytosolic RNA-sensing RIG-I/TRAF3/TBK1 antiviral signaling, stabilizing BOK-mediated pro-apoptotic and disrupting PDK1-mediated survival AKT pathways. Nucleocapsid (N) protein maintains interferon signaling and oxidative stress via mitochondrial MAVS (Refrigeri et al. 2025).

Normally, mitophagy occurs through PINK1-kinase-mediated Parkin-E3-ligase activation to assemble outer membrane poly-ubiquitination and subsequent cysteine protease ATG4B-mediated lipidation to form LC3-II for autophagosomal clearance. Viral blockade of receptor-autophagosome (p62-LC3) interaction arrests damaged mitochondrial clearance (Shang et al. 2022). Collectively, fission failure, fusion dominance, MAVS inhibition, and autophagy arrest drive persistent mitochondrial dysfunction. *Ex vivo* aging hippocampal incubation with long COVID serum downregulates mRNA expression of GTPases MFN1 and DRP1, suppressing fusion and fission, respectively (Montenegro et al. 2023), indicating CNS translation of systemic inflammation rather than direct viral invasion in LC. Transcriptomic profiling ranks MMP9 among the top ten upregulated pathways in severe versus mild/moderate COVID-19, linking growth factor signaling and ECM remodeling to mitochondrial immune-metabolic dysfunction (Wang et al. 2023).

##### *2.3.2.2. Inflammasome and innate immune activation*

SARS-CoV-2 damages mitochondria in endothelial cells and phagocytic immune cells and translocates inner-membrane phospholipid cardiolipin to the outer surface, activating NLRP3-inflammasomes to induce caspase-1-dependent secretion of IL-1β and IL-18 (Chen et al. 2023; Queiroz et al. 2024). Elevated mitochondrial ROS (mtROS) cause mitochondrial DNA (mtDNA) to leak into the cytoplasm, triggering the endosomal DNA-sensing TLR9–NF-κB pathway and the cytosolic dsDNA-responsive cGAS–STING–IRF3 cascade to drive sustained cytokine and interferon production, respectively, thereby keeping the inflammasome persistently active (Chen et al. 2023; Queiroz et al. 2024; Molnar et al. 2024; Szögi et al. 2024). Viral proteins (ORF3a, ORF9b, nucleocapsid) enhance NLRP3-inflammasome activation while blocking antiviral adapter/receptor/kinase MAVS-TOM70-TBK1 signaling (Chen et al. 2023). Up-regulated MMP9 expression, driven by cytokine/kinase (IL-1β/ERK), growth factor/survival (VEGF/PI3K-AKT), protease/kinase (thrombin/Src), structural (fibrinogen)-related actin disruption, and hypoxia-mediated tight-junction degradation, weakens the BBB to facilitate leukocyte CNS extravasation (Chen et al. 2022). In parallel, NOX2-derived ROS also activates AP-1 (c-Fos/c-Jun) in astrocytes, increasing MMP9 transcription and astrocyte movement, a process proposed to enhance ECM remodeling, BBB permeability, and neuroinflammation during brain injury (Lin et al. 2012).

#### *2.3.3. Impaired mitochondrial biogenesis and depletion*

Downregulated transcription coactivator PGC-1α, metabolic matrix enzyme citrate synthase, and outer-membrane porin VDAC1 disrupt mitochondrial biogenesis, weakening transcription factor Nrf2-mediated antioxidant defenses to permit inflammasome activation (Montenegro et al. 2023; Molnar et al. 2024). Depressed ccf-mtDNA genes (MTATP6, MTCYTB, MTND1–5) signify systemic mitochondrial depletion, causing reduced oxidative phosphorylation (OXPHOS) and ATP production, a profile characteristic of chronic phases following mtDNA release during acute COVID-19 infection (Szögi et al. 2024). Unresolved mitochondrial degradation without replenishment drives progressive bioenergetic exhaustion. Severe COVID-19 manifests a pathological network centered on MMP9, driven by hyperactive growth factor and cell-cycle signaling alongside reduced interferon responses (Wang et al. 2023). Ongoing MMP9 and MMP2 dysregulation is linked to elevated inflammatory cytokines TNF-α and IL-6 and the vasoconstrictor peptide endothelin-1, persisting 6 to 12 months post-infection in post-COVID idiopathic pulmonary fibrosis (Balan et al. 2026).

#### *2.3.4. Mitochondrial bioenergetic collapse and structural damage with cristae disruption*

SARS-CoV-2 proteins (ORF3a, NSP2/NSP4) disrupt endoplasmic reticulum-to-mitochondria $Ca^{2+}$ transfer at contact sites (MAMs) via endoplasmic reticulum (ER) lipid raft proteins ERLIN1/2, inducing sustained mitochondrial $Ca^{2+}$ overload. This drives chronic, sublethal opening of the mitochondrial permeability transition pore (mPTP), causing membrane depolarization and progressive ATP depletion without acute cell death (Chen et al. 2023; Szögi et al. 2024). Electron transport chain (ETC) disruption and $Ca^{2+}$ dysregulation elevate mtROS. Dual antioxidant failure via transcription factor/enzymatic (Nrf2/HO-1)-mediated suppression and electron carrier CoQ10 depletion causes lipid peroxidation, peroxide-scavenging/superoxide-dismutating (PRDX3/SOD1) imbalance, and mtDNA damage (Chen et al. 2023; Molnar et al. 2024; Szögi et al. 2024). Viral proteins (spike, M, ORF3a) suppress mitochondrial oxygen consumption and OXPHOS, enforcing a Warburg-like shift toward aerobic glycolysis. Lactate accumulation inhibits MAVS-dependent interferon signaling (Chen et al. 2023). Meanwhile, viral proteins (spike, ORF3a, ORF9b, and NSP4/6/7) induce cristae disruption and impair electron transport chain (ETC) complexes (NDUFV, NDUFA9, SDHA, UQCRC2, COX4I1, ATP5F1A), compromising ATP synthase-coupled OXPHOS (Chen et al. 2023; Szögi et al. 2024). Separately, bradykinin via B2 receptors in brain astrocytes activates NOX2, stimulating MAPKs (JNK1/2, p38) and Akt pathways that activate AP-1 to induce MMP9 transcription (Lin et al. 2012). Circulating MMP9 is upregulated from the earliest hospitalization in respiratory failure (Ueland et al. 2020) within a network enriched for growth factors (IGF1(HGF) signaling (Wang et al. 2023), collectively implicating MMP9 in the immune-metabolic and tissue-remodeling processes underlying severe COVID-19.

#### *2.3.5. Neuroglial and neurovascular integration*

##### *Astrocyte functional alteration*

ACE2 is expressed more in astrocytes than neurons (Kononova et al. 2025). SARS-CoV-2 preferentially infects astrocytes through the NRP1 receptor, inducing a neurotoxic secretory phenotype and metabolic changes that kill nearby neurons. This process results in cortical thinning in the left orbitofrontal and superior temporal regions (Crunfli et al. 2022).

SARS-CoV-2 infection leads to depletion of astrocytic metabolites (pyruvate, lactate, glutamine, and GABA) and downregulation of monocarboxylate transporters (MCT1/2). This disruption impairs the astrocyte-neuron lactate shuttle to drive neuronal energy deprivation (Crunfli et al. 2022). Concurrently, upregulation of the Mitochondrial $Ca^{2+}$ uniporter (MCU) and $Na^{+}/Ca^{2+}$-exchanger (NCLX) in astrocyte-derived EVs constitutes a compensatory yet inadequate response, driving persistent neuronal dysfunction in LC (Peluso et al. 2022).

### *Microglial functional alteration*

*In vitro* human cell-line studies indicate that SARS-CoV-2 spike induces microglial mtDNA depletion and phospholipid alterations, shifting metabolism toward aerobic glycolysis and pro-inflammatory signaling (Pliss et al. 2022). However, postmortem human brain analysis suggests microglia are not the primary site of active viral replication (Crunfli et al. 2022). Therefore, these mitochondrial metabolic shifts may sustain LC neuroinflammation without requiring viral persistence (Pliss et al. 2022; Refrigeri et al. 2025). SARS-CoV-2 spike protein stimulates MMP9 release from cultured human microglia, while serum MMP9 is elevated in LC patients, supporting a possible spike-induced microglial MMP9 contribution to ECM disruption and impaired neuronal connectivity during LC (Kempuraj et al. 2024).

### *Neuronal functional alterations*

Human clinical data reveal that SARS-CoV-2 S1 and N proteins are more abundant in neuron-derived than astrocyte-derived EVs. These neuron-derived EVs show ETC (Complex I, III subunits) deficits, depleted mitokines (MOTS-c, Humanin), and disrupted mitochondrial $Ca^{2+}$ homeostasis due to lower inner-membrane NCLX, MCU, and $Ca^{2+}/H^{+}$ antiporter LETM. Conversely, astrocyte-derived EVs show compensatory increases in these mitochondrial proteins, with reduced NCLX specifically tracking neuropsychiatric symptoms (Peluso et al. 2022). ACE2 is found in neurons, mostly excitatory cells (Kononova et al. 2025). The mitochondrial redox-regulatory receptor MrgE, activated by ACE2-derived anti-inflammatory Ang-(1–7) and protective alamandine heptapeptides, maintains neuronal/glial redox balance but declines with age. SARS-CoV-2 may suppress this axis, promoting mitochondrial dysfunction in LC (Valenzuela et al. 2021). Together, these alterations may disrupt brain metabolic homeostasis and perpetuate neurodegenerative and neuropsychiatric manifestations in LC.

### *Neurovascular alterations*

The SARS-CoV-2 spike induces BBB dysfunction by internalizing through ACE2. Viral S1 domain localizes to the nucleus, increasing GTPase Rab5-mediated trafficking and barrier leakiness. Consequently, the active trimer suppresses nutrient delivery (transferrin, dextran). Both effects trigger mitochondrial metabolic deficits (fragmented TOM20-labelled networks, reduced ATP) without apoptosis (Kim et al. 2021). SARS-CoV-2 induces endothelial pseudo-hypoxia shift marked by HIF-1α upregulation and ACE2 suppression. This increases soluble pattern recognition receptor PTX3-mediated and growth factor FGF2-dependent angiogenic signaling, triggering RELB-mediated non-canonical NF-κB activation and Mfn2-driven mitochondrial hyper-fusion. Consequently, tight junction proteins (ZO-1, claudin-5) initially rise before metalloproteinase inhibitor TIMP-1 promotes junctional instability, culminating in caspase-3-mediated apoptosis and endothelial degradation underlying BBB instability (Motta et al. 2023). These metabolically stressed cells then acquire a matrix-remodeling phenotype. SARS-CoV-2 upregulates MMP9, selectively degrading basement membrane collagen IV while sparing tight junctions (Zhang et al. 2021). This proteolytic neurovascular injury persists 6–12 months post-COVID, driven by sustained MMP9/MMP2 dysregulation concurrent with elevated endothelin-1 and endothelial adhesion molecules (Balan et al. 2026). Collectively, MMP9 emerges as a central downstream effector linking SARS-CoV-2-induced endothelial dysfunction to extracellular matrix degradation, neurovascular inflammation, and progressive BBB impairment, within COVID-19-associated neurovascular pathology (Chen et al. 2022).

## 2.4. BBB disruption in LC neuropathology

BBB permeability increases via three linked pathways. SARS-CoV-2-induced pseudo-hypoxia shift drives non-canonical NF-κB (RELB-NFKB2) pathway to trigger endothelial apoptosis (Motta et al. 2023), reinforced by canonical NF-κB signaling via mtDNA leakage-driven TLR9-NFκB and cGAS-STING-IRF3 axes (Chen et al. 2023; Szögi et al. 2024). Viral protease Mpro cleaves NF-κB Essential Modulator (NEMO) (Motta et al. 2023). Spike protein dysregulates Rab5 GTPase to disrupt endosomal trafficking (Kim et al. 2021). These share a common upstream node. Spike-ACE2 interaction suppresses PI3K/AKT/mTOR signaling in endothelial cells (Li et al. 2021). Both RELB activation and Rab5-mediated trafficking disruption converge downstream of PI3K/AKT1 (Motta et al. 2023), implicating AKT1 suppression as the central determinant of endothelial vulnerability across all three mechanisms.

These converging pathways culminate in MMP9 activation, driven by inflammatory (IL-1β/ERK, VEGF/PI3K/AKT, thrombin/Src) and oxidative stress (NOX2–ROS–AP-1) signaling (Lin et al. 2012; Chen et al. 2022). Activated MMP9 degrades vascular basement-membrane collagen IV, promoting ECM remodeling and BBB permeability rather than primary tight-junction disruption. Its persistent elevation in acute and LC drives endothelial dysfunction and neurovascular barrier failure (Ueland et al. 2020; Bonetto et al. 2022; Wang et al. 2023; Balan et al. 2026). Clinically, this degradation establishes a systemic-to-CNS pathogenic bridge where MMP9-mediated barrier disruption (Bonetto et al. 2022) acts alongside spike–fibrinogen microclots and capillary obstruction (Talkington et al. 2024) to perpetuate cerebral hypoperfusion and LC neurological sequelae.

## 3. *In Silico* validation of the AKT–MMP9 axis in clinical LC cognitive impairment dataset

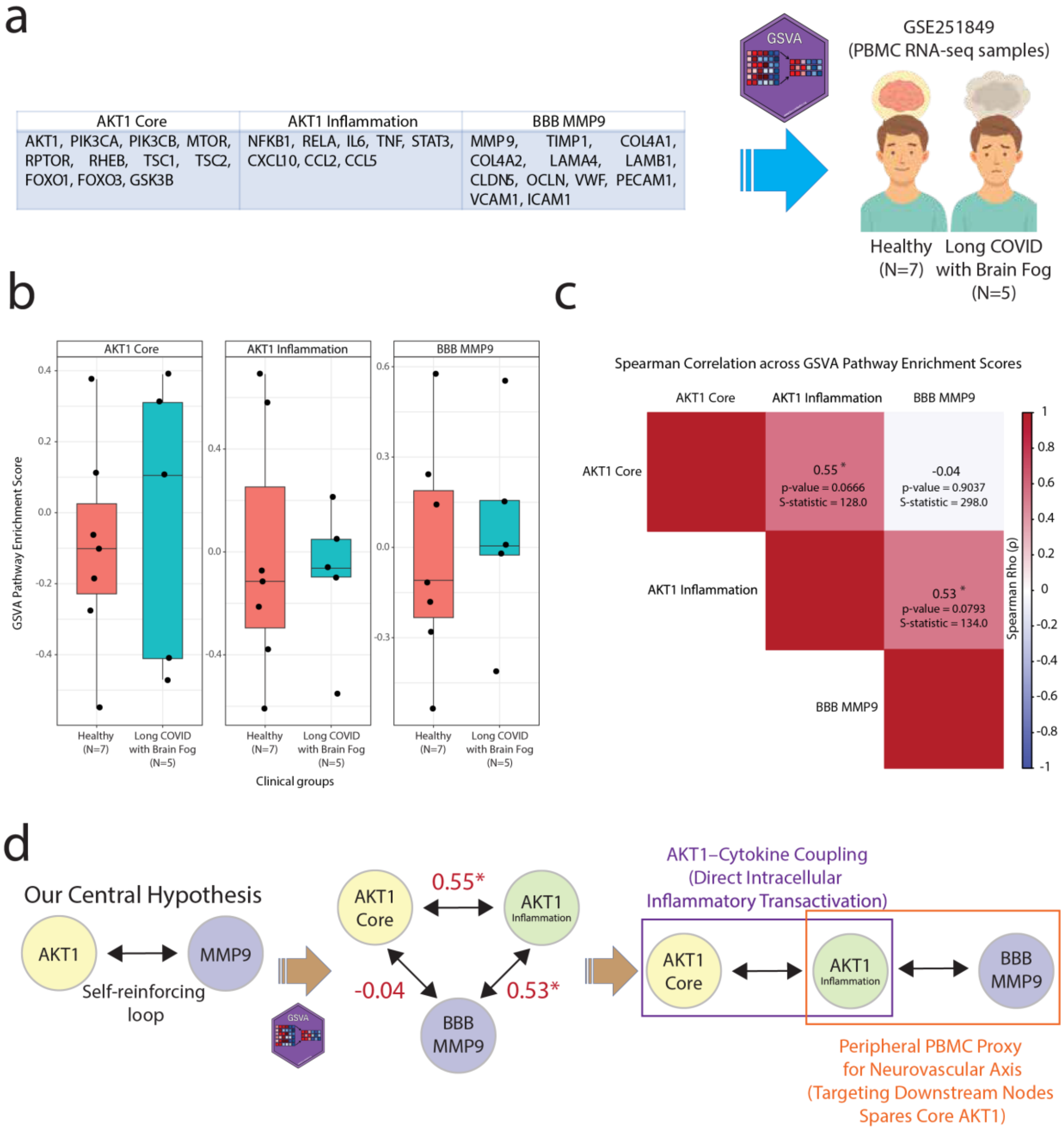

| AKT1 Core | AKT1 Inflammation | BBB MMP9 |
| --- | --- | --- |
| AKT1, PIK3CA, PIK3CB, MTOR, RPTOR, RHEB, TSC1, TSC2, FOXO1, FOXO3, GSK3B | NFKB1, RELA, IL6, TNF, STAT3, CXCL10, CCL2, CCL5 | MMP9, TIMP1, COL4A1, COL4A2, LAMA4, LAMB1, CLDN5, OCLN, VWF, PECAM1, VCAM1, ICAM1 |

***Fig. 2. Exploratory transcriptomic analysis of the peripheral AKT1–MMP9 axis in Long COVID with brain fog (GSE251849; PBMC RNA-seq; 7 healthy controls, 5 patients).*** *(a) Gene Set Variation Analysis (GSVA)*

*workflow and the three curated gene modules. (b) GSVA enrichment scores per group (Healthy, salmon; Brain Fog, teal; points, individual participants); Wilcoxon rank-sum tests showed no between-group differences (**Supplementary Table S1**). (c) Pairwise Spearman correlations ($\rho$) between module scores across all participants ($N = 12$), with p-values; asterisks mark trend-level correlations ($p < 0.10$) (**Supplementary Table S2**). (d) Conceptual model: central AKT1–MMP9 hypothesis (left), observed correlations (middle), and resulting mediated model (right).*

To clinically contextualize the proposed brain-related AKT1–MMP9 axis described in the preceding sections, we analyzed available transcriptomic clinical data of peripheral blood mononuclear cell (PBMC) from the public dataset GSE251849 (Greene et al. 2024), comprising healthy controls ($N = 7$) and LC patients with brain fog ($N = 5$). Based on the literature evidence (vide **Supplementary file S1**), we curated following three functional gene modules (**Fig. 2a**) from genes whose expression profiles were available in the above dataset: (i) ‘AKT1 Core’ (11 genes related to upstream PI3K/AKT/mTOR regulators), (ii) ‘AKT1 Inflammation’ (8 genes related to NF-κB/STAT3-driven effectors) and (iii) ‘BBB MMP9’ (12 genes related to matrix, junction, and adhesion markers).

We applied Gene Set Variation Analysis(Hänzelmann et al. 2013) (GSVA v2.6.3 in R-language; *gsvaParam*), an unsupervised, non-parametric method, to all genes in the three curated modules to estimate sample-wise gene set enrichment scores through kernel-based estimation of the empirical cumulative gene expression distribution function, independently of phenotypic labels. This gene-to-pathway transformation reduces gene-specific noise and facilitates biologically interpretable pathway-level variation analysis. Wilcoxon rank-sum tests showed no significant (all $p > 0.75$) between-group differences in module scores (**Fig. 2b**). However, Spearman analysis across all subjects ($N = 12$) revealed a stepwise pattern, with moderate positive associations between ‘AKT1 Core’ and ‘AKT inflammation’ and between ‘AKT inflammation’ and ‘BBB MMP9’, whereas the direct association between ‘AKT1 Core’ and ‘BBB MMP9’was negligible (**Figs. 2c-d**).

These findings indicate that peripheral AKT1 activity influences the BBB indirectly through an inflammatory intermediary, supporting our proposed mechanistic model (**Fig. 2d**). Although gene-module correlations did not reach statistical significance, likely owing to the small sample size and cellular heterogeneity of bulk PBMCs, their stepwise pattern is concordant with the literature-based biochemical mechanisms described in the preceding sections. Future cell-type-specific validation could help resolve this cellular heterogeneity by identifying the cellular source and clinical relevance of the peripheral signature. Collectively, the transcriptomic pattern provides preliminary peripheral support for the proposed signaling axis, in which PI3K/AKT signaling can interact with NF-κB-dependent transcriptional pathways regulating MMP9, and may represent a measurable peripheral correlate of neurovascular disturbances in LC.

## 4. Therapeutic strategies targeting the AKT1-Inflammatory-MMP9 axis in neurological LC

Our clinical transcriptomic analysis shows that intracellular AKT1 hyperactivation interacts with inflammatory signals to affect extracellular matrix markers. Therefore, treatments targeting single molecule are probably insufficient. We suggest a multi-target therapeutic approach to adjusts inflammatory checkpoints, restore autophagy, and protect neurovascular health while maintaining normal cell function.

### 4.1. Pharmacological modulation of inflammatory and matrix cascades

Several drugs show promise in controlling the AKT1–MMP9 pathway. Statins, HMG-CoA reductase inhibitors, have anti-inflammatory and blood vessel-protecting effects beyond lowering cholesterol. They maintain the blood-brain barrier by suppressing RhoA/ROCK signaling, increase PTEN expression to limit overactive PI3K/AKT/mTOR activity, and block NF-kB and AP-1 from increasing MMP9 production. This prevents extracellular matrix breakdown and neurovascular damage (Zhang et al. 2020). Selective inhibitors that act on key signaling points, like the JAK inhibitor baricitinib, can reduce inflammation by blocking IL-6 and IFN-gamma-driven JAK/STAT signaling. This lowers the release of pro-inflammatory cytokines from microglia and helps T-cells work properly (Hu et al. 2023; Makabe et al. 2024). Doxycycline, a type of tetracycline, can block MMP9 activity at the blood-brain barrier by binding to its active site. This stops the breakdown of the basement membrane, prevents elastin-binding protein cleavage, and keeps the blood-brain barrier stable (Lee et al. 2009). These examples show that it is possible to target downstream effectors without directly inhibiting AKT1.

### 4.2. Dietary, metabolic, and autophagy-restorative interventions

Strategies like intermittent fasting and reducing refined sugar intake can change how cells use energy, affect redox balance, and promote autophagy by influencing key energy sensors such as mTOR and AMPK (Bunker et al. 2025). Nutrient reduction lowers overactive PI3K/AKT/mTOR signaling and activates the AMPK-ULK1 pathway. This removes the block on BECN1, allowing cells to clear damaged mitochondria, misfolded proteins, and lingering viral proteins (Russell et al. 2013; Hannan et al. 2020; Bunker et al. 2025). In addition to dietary changes, certain antioxidants and mitochondrial redox modulators such as coenzyme Q10 (Hargreaves and Mantle 2021; Barletta et al. 2023), N-acetylcysteine (NAC), curcumin, B vitamins, vitamin D (Marchesi et al. 2025), and melatonin (Lempesis et al. 2024) can help lower excess mitochondrial ROS. They do this by boosting the body’s own antioxidant defenses through Nrf2. These substances also reduce ROS-driven NF-kB and AP-1 activity, which leads to less MMP9 production. As a result, they help lower chronic neuroinflammation and protect the neurovascular matrix (Kempuraj et al. 2024).

### 4.3. Targeted nanomedicine and gene silencing interventions

Bioengineered EVs that can cross the BBB, especially exosomes carrying microRNA or siRNA, provide a precise way to break the link between overactive AKT1 signaling and MMP9-driven matrix breakdown. These nanocarriers can silence PI3K/AKT/mTOR signaling in immune and brain cells, stopping MMP9 from damaging the basement membrane and causing neuroinflammation (Iranpanah et al. 2023). Using exosome-based therapies can disrupt this harmful signaling and help restore cell energy balance and neurovascular health in LC (Iranpanah et al. 2023; León-Moreno et al. 2023).

Given the mediated, inflammation-dependent link observed between AKT1 activity and BBB-associated markers in our transcriptomic analysis, combination regimens that pair an upstream AKT1/mTOR modulator with a downstream anti-inflammatory or MMP9-directed agent may offer better therapeutic leverage than single-target strategies, while sparing baseline AKT1 homeostasis.

## 5. Conclusions

Neurological LC may arise from interconnected and mutually reinforcing processes across multiple biological systems rather than a single pathway. The novelty of this review lies in its dual perspective, combining literature-based mechanistic evidence with patient-derived *in silico* analysis of peripheral transcriptomic data to assess the systemic plausibility of the AKT1–MMP9 axis in LC neuropathology. Collectively, the literature supports a potential feed-forward AKT1–MMP9 network that integrates neuroinflammatory, metabolic, autophagic, and neurovascular dysfunction across multiple CNS cell types. Complementary *in silico* analysis of patient-derived transcriptomic analyses reveals a stepwise AKT1-inflammation-BBB/matrix pattern, providing preliminary and hypothesis-generating support for this indirect AKT1–MMP9 framework. While the direction and consequences of AKT1 and MMP9 activity appear highly cell type- and context-dependent, their proposed interplay offers a unifying model for LC-neuropathology and highlights a rationale for multimodal therapeutic strategies targeting interconnected inflammatory, metabolic, and neurovascular pathways including engineered EV-based therapies. However, direct CNS-specific, cell-resolved and longitudinal studies are nevertheless required to establish causality and determine clinical utility.

## Acknowledgments

The authors thank the CPEPA-UGC Centre for “Electrophysiological and Neuro-imaging Studies including Mathematical Modeling and Department of Physiology, University of Calcutta, for institutional support and research facilities.

## Research ethics

Not applicable. This narrative review is based on previously published literature and did not involve recruiting human participants or using animals.

## Informed consent

Not applicable.

## Author Contributions

Both authors have accepted responsibility for the entire content of this manuscript and approved its submission. Suvojit Hazra and Nilkanta Chakrabarti conceptualized the study. Suvojit Hazra performed the analysis and drafted the manuscript. Nilkanta Chakrabarti supervised the study and critically reviewed and edited the manuscript.

## Use of Large Language Models, AI and Machine Learning Tools

During manuscript preparation, the authors used Claude Opus 5.5 (Anthropic PBC) to improve readability. The authors reviewed and edited all content and take full responsibility for the publication.

## Conflict of Interest

The authors declare no conflicts of interest.

## Research Funding

This research received no specific grant from any funding agency in the public, commercial, or not-for-profit sectors.

## Data Availability Statement

Not applicable. No data were generated during the current study. All data supporting the findings of this review are available within the published articles included in the review.

## Supplementary Information

Supplementary information is provided in the Supplementary File S1.

# References

Aid M, Boero-Teyssier V, McMahan K, et al (2026) Long COVID involves activation of proinflammatory and immune exhaustion pathways. Nat Immunol 27:61–71. https://doi.org/10.1038/s41590-025-02353-x

Al Masoodi WTM, Radhi SW, Abdalsada HK, et al (2025) Increased galanin-galanin receptor 1 signaling, inflammation, and insulin resistance are associated with affective symptoms and chronic fatigue syndrome due to long COVID. PLoS ONE 20:e0316373. https://doi.org/10.1371/journal.pone.0316373

Alves VS, Santos SACS, Leite-Aguiar R, et al (2023) SARS-CoV-2 Spike protein alters microglial purinergic signaling. Front Immunol 14:1158460. https://doi.org/10.3389/fimmu.2023.1158460

Appelberg S, Gupta S, Svensson Akusjärvi S, et al (2020) Dysregulation in Akt/mTOR/HIF-1 signaling identified by proteo-transcriptomics of SARS-CoV-2 infected cells. Emerg Microbes Infect 9:1748–1760. https://doi.org/10.1080/22221751.2020.1799723

Balan OV, Malysheva IE, Tikhonovich EL, Lysenko LA (2026) Dysregulation of MMP-2 and MMP-9 in Post-COVID-19 and IPF: Correlations with Systemic Inflammation and Endothelial Dysfunction. JCM 15:671. https://doi.org/10.3390/jcm15020671

Barajas A, Riquelme-Alacid G, Vera-Montecinos A, Ramos B (2026) Cognition, Cytokines, Blood–Brain Barrier, and Beyond in COVID-19: A Narrative Review. IJMS 27:546. https://doi.org/10.3390/ijms27010546

Barletta MA, Marino G, Spagnolo B, et al (2023) Coenzyme Q10 + alpha lipoic acid for chronic COVID syndrome. Clin Exp Med 23:667–678. https://doi.org/10.1007/s10238-022-00871-8

Basile MS, Cavalli E, McCubrey J, et al (2022) The PI3K/Akt/mTOR pathway: A potential pharmacological target in COVID-19. Drug Discov Today 27:848–856. https://doi.org/10.1016/j.drudis.2021.11.002

Blazhenets G, Schroeter N, Bormann T, et al (2021) Slow but Evident Recovery from Neocortical Dysfunction and Cognitive Impairment in a Series of Chronic COVID-19 Patients. J Nucl Med 62:910–915. https://doi.org/10.2967/jnumed.121.262128

Boesl F, Goereci Y, Schweitzer F, et al (2024) Cognitive decline in post-COVID-19 syndrome does not correspond with persisting neuronal or astrocytic damage. Sci Rep 14:5326. https://doi.org/10.1038/s41598-024-55881-1

Bonetto V, Pasetto L, Lisi I, et al (2022) Markers of blood-brain barrier disruption increase early and persistently in COVID-19 patients with neurological manifestations. Front Immunol 13:1070379. https://doi.org/10.3389/fimmu.2022.1070379

Bunker T, Horne BD, Baldwin MD, et al (2025) Intermittent fasting and a no-sugar diet for Long COVID symptoms: a randomized crossover trial. Sci Rep 15:27563. https://doi.org/10.1038/s41598-025-07461-0

Chang H, Chen E, Hu Y, et al (2024) Extracellular Vesicles: The Invisible Heroes and Villains of COVID-19 Central Neuropathology. Adv Sci (Weinh) 11:e2305554. https://doi.org/10.1002/advs.202305554

Chen L, Cai Q, Zheng P (2025) Mitochondrial metabolic rescue in post-COVID-19 syndrome: MR spectroscopy insights and precision nutritional therapeutics. Front Immunol 16:1597370. https://doi.org/10.3389/fimmu.2025.1597370

Chen T-H, Chang C-J, Hung P-H (2023) Possible Pathogenesis and Prevention of Long COVID: SARS-CoV-2-Induced Mitochondrial Disorder. IJMS 24:8034. https://doi.org/10.3390/ijms24098034

Chen Y, Yang W, Chen F, Cui L (2022) COVID-19 and cognitive impairment: neuroinvasive and blood–brain barrier dysfunction. J Neuroinflammation 19:222. https://doi.org/10.1186/s12974-022-02579-8

Cheung SW, Bhavnani E, Simmons DG, et al (2024) Perineuronal nets are phagocytosed by MMP-9 expressing microglia and astrocytes in the SOD1G93A ALS mouse model. Neuropathol Appl Neurobiol 50:e12982. https://doi.org/10.1111/nan.12982

Colon ZA, Chan SC, Maguire-Zeiss KA (2025) Age-related inflammatory changes and perineuronal net dynamics: implications for aging. J Neuroinflammation 22:274. https://doi.org/10.1186/s12974-025-03568-3

Crunfli F, Carregari VC, Veras FP, et al (2022) Morphological, cellular, and molecular basis of brain infection in COVID-19 patients. Proc Natl Acad Sci USA 119:e2200960119. https://doi.org/10.1073/pnas.2200960119

Datta SR, Dudek H, Tao X, et al (1997) Akt phosphorylation of BAD couples survival signals to the cell-intrinsic death machinery. Cell 91:231–241. https://doi.org/10.1016/s0092-8674(00)80405-5

de Almeida IM, Tosta BR, Pena L da C, et al (2024) Genetic signatures of AKT1 variants associated with worse COVID-19 outcomes - a multicentric observational study. Front Immunol 15:1422349. https://doi.org/10.3389/fimmu.2024.1422349

De Melo BP, Da Silva JAM, Rodrigues MA, et al (2025) SARS-CoV-2 Spike Protein and Long COVID—Part 2: Understanding the Impact of Spike Protein and Cellular Receptor Interactions on the Pathophysiology of Long COVID Syndrome. Viruses 17:619. https://doi.org/10.3390/v17050619

DeOre BJ, Tran KA, Andrews AM, et al (2021) SARS-CoV-2 Spike Protein Disrupts Blood-Brain Barrier Integrity via RhoA Activation. J Neuroimmune Pharmacol 16:722–728. https://doi.org/10.1007/s11481-021-10029-0

El-Arif G, Khazaal S, Farhat A, et al (2022) Angiotensin II Type I Receptor (AT1R): The Gate towards COVID-19-Associated Diseases. Molecules 27:2048. https://doi.org/10.3390/molecules27072048

Gassen NC, Papies J, Bajaj T, et al (2021) SARS-CoV-2-mediated dysregulation of metabolism and autophagy uncovers host-targeting antivirals. Nat Commun 12:3818. https://doi.org/10.1038/s41467-021-24007-w

Godlewska BR, Sylvester AL, Emir UE, et al (2025) Brain and muscle chemistry in myalgic encephalitis/chronic fatigue syndrome (ME/CFS) and long COVID: a 7T magnetic resonance spectroscopy study. Mol Psychiatry 30:5215–5226. https://doi.org/10.1038/s41380-025-03108-8

Greene C, Connolly R, Brennan D, et al (2024) Blood–brain barrier disruption and sustained systemic inflammation in individuals with long COVID-associated cognitive impairment. Nat Neurosci 27:421–432. https://doi.org/10.1038/s41593-024-01576-9

Guedj E, Campion JY, Dudouet P, et al (2021) 18F-FDG brain PET hypometabolism in patients with long COVID. Eur J Nucl Med Mol Imaging 48:2823–2833. https://doi.org/10.1007/s00259-021-05215-4

Guo S, Som AT, Waeber C, Lo EH (2012) Vascular neuroprotection via TrkB- and Akt-dependent cell survival signaling. Journal of Neurochemistry 123:58–64. https://doi.org/10.1111/j.1471-4159.2012.07944.x

Gutman EG, Salvio AL, Fernandes RA, et al (2024) Long COVID: plasma levels of neurofilament light chain in mild COVID-19 patients with neurocognitive symptoms. Mol Psychiatry 29:3106–3116. https://doi.org/10.1038/s41380-024-02554-0

Hannan MdA, Rahman MdA, Rahman MS, et al (2020) Intermittent fasting, a possible priming tool for host defense against SARS-CoV-2 infection: Crosstalk among calorie restriction, autophagy and immune response. Immunology Letters 226:38–45. https://doi.org/10.1016/j.imlet.2020.07.001

Hänzelmann S, Castelo R, Guinney J (2013) GSVA: gene set variation analysis for microarray and RNA-seq data. BMC Bioinformatics 14:7. https://doi.org/10.1186/1471-2105-14-7

Hargreaves IR, Mantle D (2021) COVID-19, Coenzyme Q10 and Selenium. In: Guest PC (ed) Identification of Biomarkers, New Treatments, and Vaccines for COVID-19. Springer International Publishing, Cham, pp 161–168

Hazra S, Chaudhuri AG, Tiwary BK, Chakrabarti N (2022) Integrated network-based multiple computational analyses for identification of co-expressed candidate genes associated with neurological manifestations of COVID-19. Sci Rep 12:17141. https://doi.org/10.1038/s41598-022-21109-3

Hazra S, Chaudhuri AG, Tiwary BK, Chakrabarti N (2020) Matrix metallopeptidase 9 as a host protein target of chloroquine and melatonin for immunoregulation in COVID-19: A network-based meta-analysis. Life Sciences 257:118096. https://doi.org/10.1016/j.lfs.2020.118096

He K, Yu X, Xia L, et al (2025) A new perspective on the regulation of neuroinflammation in intracerebral hemorrhage: mechanisms of NLRP3 inflammasome activation and therapeutic strategies. Front Immunol 16:1526786. https://doi.org/10.3389/fimmu.2025.1526786

Hou P, Wang X, Wang H, et al (2023) The ORF7a protein of SARS-CoV-2 initiates autophagy and limits autophagosome-lysosome fusion via degradation of SNAP29 to promote virus replication. Autophagy 19:551–569. https://doi.org/10.1080/15548627.2022.2084686

Hou Y, Gu T, Ni Z, et al (2025) Global Prevalence of Long COVID, Its Subtypes, and Risk Factors: An Updated Systematic Review and Meta-analysis. Open Forum Infectious Diseases 12:ofaf533. https://doi.org/10.1093/ofid/ofaf533

Hu Q, Bian Q, Rong D, et al (2023) JAK/STAT pathway: Extracellular signals, diseases, immunity, and therapeutic regimens. Front Bioeng Biotechnol 11:1110765. https://doi.org/10.3389/fbioe.2023.1110765

Iranpanah A, Kooshki L, Moradi SZ, et al (2023) The Exosome-Mediated PI3K/Akt/mTOR Signaling Pathway in Neurological Diseases. Pharmaceutics 15:1006. https://doi.org/10.3390/pharmaceutics15031006

Jain M, Singh MK, Shyam H, et al (2021) Role of JAK/STAT in the Neuroinflammation and its Association with Neurological Disorders. Annals of Neurosciences 28:191–200. https://doi.org/10.1177/09727531211070532

Jedrzejewska A, Kawecka A, Braczko A, et al (2023) Changes in Adenosine Deaminase Activity and Endothelial Dysfunction after Mild Coronavirus Disease-2019. IJMS 24:13140. https://doi.org/10.3390/ijms241713140

Jin R, Xiao AY, Li J, et al (2019) PI3Kγ (Phosphoinositide 3-Kinase-γ) Inhibition Attenuates Tissue-Type Plasminogen Activator–Induced Brain Hemorrhage and Improves Microvascular Patency After Embolic Stroke. Hypertension 73:206–216. https://doi.org/10.1161/HYPERTENSIONAHA.118.12001

Junqueira C, Crespo Â, Ranjbar S, et al (2022) FcγR-mediated SARS-CoV-2 infection of monocytes activates inflammation. Nature 606:576–584. https://doi.org/10.1038/s41586-022-04702-4

Kawecka A, Stawarska K, Romanowska-Kocejko M, et al (2025) Adenosine deaminase mediates endothelial inflammation via an ADA1-CD26 interaction in post-COVID. Front Pharmacol 16:1578973. https://doi.org/10.3389/fphar.2025.1578973

Kempuraj D, Tsilioni I, Aenlle KK, et al (2024) Long COVID elevated MMP-9 and release from microglia by SARS-CoV-2 Spike protein. Transl Neurosci 15:20220352. https://doi.org/10.1515/tnsci-2022-0352

Kim ES, Jeon M-T, Kim K-S, et al (2021) Spike Proteins of SARS-CoV-2 Induce Pathological Changes in Molecular Delivery and Metabolic Function in the Brain Endothelial Cells. Viruses 13:2021. https://doi.org/10.3390/v13102021

Kononova SV, Bobkova NV, Poltavtseva RA, et al (2025) ACE2: Friend or Foe in Post-COVID-19 Neurodegeneration? IJMS 26:11104. https://doi.org/10.3390/ijms262211104

Lai Y-J, Liu S-H, Manachevakul S, et al (2023) Biomarkers in long COVID-19: A systematic review. Front Med (Lausanne) 10:1085988. https://doi.org/10.3389/fmed.2023.1085988

Lawrence MR, Arnetz JE, Counts SE, et al (2025) Self-reported health, neuropsychological tests and biomarkers in fully recovered COVID-19 patients vs patients with post-COVID cognitive symptoms: A pilot study. PLoS ONE 20:e0315486. https://doi.org/10.1371/journal.pone.0315486

Leal VNC, Bork F, Mateo Tortola M, et al (2025) Bruton’s tyrosine kinase (BTK) and matrix metalloproteinase-9 (MMP-9) regulate NLRP3 inflammasome-dependent cytokine and neutrophil extracellular trap responses in primary neutrophils. J Allergy Clin Immunol 155:569–582. https://doi.org/10.1016/j.jaci.2024.10.035

Lee H, Park J-W, Kim S-P, et al (2009) Doxycycline inhibits matrix metalloproteinase-9 and laminin degradation after transient global cerebral ischemia. Neurobiology of Disease 34:189–198. https://doi.org/10.1016/j.nbd.2008.12.012

Lee T-H, Liu P-S, Tsai M-M, et al (2020) The COX-2-derived PGE2 autocrine contributes to bradykinin-induced matrix metalloproteinase-9 expression and astrocytic migration via STAT3 signaling. Cell Commun Signal 18:185. https://doi.org/10.1186/s12964-020-00680-0

Legutko D, Bijoch L, Olszak G, et al (2025) BDNF-driven synaptic plasticity requires autocrine matrix metalloproteinase-9 activity. Sci Adv 11:eadx2369. https://doi.org/10.1126/sciadv.adx2369

Lempesis I, Georgakopoulou V, Reiter R, Spandidos D (2024) A mid-pandemic night’s dream: Melatonin, from harbinger of anti-inflammation to mitochondrial savior in acute and long COVID-19 (Review). Int J Mol Med 53:28. https://doi.org/10.3892/ijmm.2024.5352

León-Moreno LC, Reza-Zaldívar EE, Hernández-Sapiéns MA, et al (2023) Mesenchymal Stem Cell-Based Therapies in the Post-Acute Neurological COVID Syndrome: Current Landscape and Opportunities. Biomolecules 14:8. https://doi.org/10.3390/biom14010008

Li F, Li J, Wang P-H, et al (2021) SARS-CoV-2 spike promotes inflammation and apoptosis through autophagy by ROS-suppressed PI3K/AKT/mTOR signaling. Biochimica et Biophysica Acta (BBA) - Molecular Basis of Disease 1867:166260. https://doi.org/10.1016/j.bbadis.2021.166260

Lin C-C, Hsieh H-L, Shih R-H, et al (2012) NADPH oxidase 2-derived reactive oxygen species signal contributes to bradykinin-induced matrix metalloproteinase-9 expression and cell migration in brain astrocytes. Cell Commun Signal 10:35. https://doi.org/10.1186/1478-811X-10-35

Ma P, Huang N, Tang J, et al (2023) The TRPM4 channel inhibitor 9-phenanthrol alleviates cerebral edema after traumatic brain injury in rats. Front Pharmacol 14:1098228. https://doi.org/10.3389/fphar.2023.1098228

Makabe K, Okada H, Tachibana N, et al (2024) Baricitinib ameliorates inflammatory and neuropathic pain in collagen antibody-induced arthritis mice by modulating the IL-6/JAK/STAT3 pathway and CSF-1 expression in dorsal root ganglion neurons. Arthritis Res Ther 26:121. https://doi.org/10.1186/s13075-024-03354-1

Marchesi N, Allegri M, Bruno GM, et al (2025) Exploring the Potential of Dietary Supplements to Alleviate Pain Due to Long COVID. Nutrients 17:1287. https://doi.org/10.3390/nu17071287

Maziz MNH, Chakravarthi S, Aung T, et al (2025) Microglia-Mediated Neuroinflammation Through Phosphatidylinositol 3-Kinase Signaling Causes Cognitive Dysfunction. IJMS 26:7212. https://doi.org/10.3390/ijms26157212

Meyer F, Traidl S, Ameri M, et al (2026) Distinguishing post-COVID from long-COVID in adults: Development and validation of a biomarker signature using targeted proteomics and machine learning in a cross-sectional observational study. PLoS One 21:e0338451. https://doi.org/10.1371/journal.pone.0338451

Michalak KP, Michalak AZ, Brenk-Krakowska A (2025) Acute COVID-19 and LongCOVID syndrome – molecular implications for therapeutic strategies - review. Front Immunol 16:1582783. https://doi.org/10.3389/fimmu.2025.1582783

Moen JK, Baker CA, Iwasaki A (2025) Neuroimmune pathophysiology of long COVID. Psychiatry Clin Neurosci 79:514–530. https://doi.org/10.1111/pcn.13855

Möller M, Borg K, Janson C, et al (2023) Cognitive dysfunction in post-COVID-19 condition: Mechanisms, management, and rehabilitation. J Intern Med 294:563–581. https://doi.org/10.1111/joim.13720

Molnar T, Lehoczki A, Fekete M, et al (2024) Mitochondrial dysfunction in long COVID: mechanisms, consequences, and potential therapeutic approaches. GeroScience 46:5267–5286. https://doi.org/10.1007/s11357-024-01165-5

Montenegro YHA, Bobermin LD, Sesterheim P, et al (2023) Serum of COVID-19 patients changes neuroinflammation and mitochondrial homeostasis markers in hippocampus of aged rats. J Neurovirol 29:577–587. https://doi.org/10.1007/s13365-023-01156-w

Motta CS, Torices S, Da Rosa BG, et al (2023) Human Brain Microvascular Endothelial Cells Exposure to SARS-CoV-2 Leads to Inflammatory Activation through NF-κB Non-Canonical Pathway and Mitochondrial Remodeling. Viruses 15:745. https://doi.org/10.3390/v15030745

Mubarak MM, Baba IA, Wani ZA, et al (2025) Matrix metalloproteinase-9 (MMP-9): A macromolecular mediator in CNS infections: A review. International Journal of Biological Macromolecules 311:143902. https://doi.org/10.1016/j.ijbiomac.2025.143902

Parums DV (2024) Long COVID or Post-Acute Sequelae of SARS-CoV-2 Infection (PASC) and the Urgent Need to Identify Diagnostic Biomarkers and Risk Factors. Med Sci Monit 30:e946512. https://doi.org/10.12659/MSM.946512

Patterson BK, Francisco EB, Yogendra R, et al (2021) Persistence of SARS CoV-2 S1 Protein in CD16+ Monocytes in Post-Acute Sequelae of COVID-19 (PASC) up to 15 Months Post-Infection. Front Immunol 12:746021. https://doi.org/10.3389/fimmu.2021.746021

Pechanova O, Paulis L (2025) Nitric Oxide at the Nexus of ACE2 Biology and COVID-19: Implications for Cardiovascular and Neurodegenerative Comorbidities. Physiol Res S171. https://doi.org/10.33549/physiolres.935729

Peluso MJ, Deeks SG, Mustapic M, et al (2022) SARS-CoV-2 and Mitochondrial Proteins in Neural-Derived Exosomes of COVID-19. Ann Neurol 91:772–781. https://doi.org/10.1002/ana.26350

Petrella C, Nenna R, Petrarca L, et al (2022) Serum NGF and BDNF in Long-COVID-19 Adolescents: A Pilot Study. Diagnostics 12:1162. https://doi.org/10.3390/diagnostics12051162

Pliss A, Kuzmin AN, Prasad PN, Mahajan SD (2022) Mitochondrial Dysfunction: A Prelude to Neuropathogenesis of SARS-CoV-2. ACS Chem Neurosci 13:308–312. https://doi.org/10.1021/acschemneuro.1c00675

Popa E, Popa AE, Poroch M, et al (2025) The Molecular Mechanisms of Cognitive Dysfunction in Long COVID: A Narrative Review. Int J Mol Sci 26:5102. https://doi.org/10.3390/ijms26115102

Proal AD, VanElzakker MB (2021) Long COVID or Post-acute Sequelae of COVID-19 (PASC): An Overview of Biological Factors That May Contribute to Persistent Symptoms. Front Microbiol 12:698169. https://doi.org/10.3389/fmicb.2021.698169

Qorri B, Kalaydina R-V, Velickovic A, et al (2018) Agonist-Biased Signaling via Matrix Metalloproteinase-9 Promotes Extracellular Matrix Remodeling. Cells 7:117. https://doi.org/10.3390/cells7090117

Queiroz MAF, Brito WRDS, Pereira KAS, et al (2024) Severe COVID-19 and long COVID are associated with high expression of STING, cGAS and IFN-α. Sci Rep 14:4974. https://doi.org/10.1038/s41598-024-55696-0

Ramer V, Van Montfrans GA (2026) Persistent prostaglandin E2 upregulation and hormonal multi-resistance: A hypothesis for long COVID. Biochemistry and Biophysics Reports 46:102518. https://doi.org/10.1016/j.bbrep.2026.102518

Refrigeri M, Tola A, Mogavero R, et al (2025) Mechanisms of Mitochondrial Impairment by SARS-CoV-2 Proteins: A Nexus of Pathogenesis with Significant Biochemical and Clinical Implications. IJMS 26:9885. https://doi.org/10.3390/ijms26209885

Rempe RG, Hartz AM, Bauer B (2016) Matrix metalloproteinases in the brain and blood–brain barrier: Versatile breakers and makers. J Cereb Blood Flow Metab 36:1481–1507. https://doi.org/10.1177/0271678X16655551

Rodriguez-Perez AI, Serrano-Heras G, Labandeira CM, et al (2025) Serum angiotensin type-1 receptor autoantibodies and neurofilament light chain as markers of neuroaxonal damage in post-COVID patients. Front Immunol 16:1571027. https://doi.org/10.3389/fimmu.2025.1571027

Romorini L, Garate X, Neiman G, et al (2016) AKT/GSK3β signaling pathway is critically involved in human pluripotent stem cell survival. Sci Rep 6:35660. https://doi.org/10.1038/srep35660

Ruiz VY, Calderon TM, Leon-Rivera R, et al (2025) Single-cell analysis of CD14+CD16+ monocytes identifies a subpopulation with an enhanced migratory and inflammatory phenotype. Front Immunol 16:1475480. https://doi.org/10.3389/fimmu.2025.1475480

Russell RC, Tian Y, Yuan H, et al (2013) ULK1 induces autophagy by phosphorylating Beclin-1 and activating VPS34 lipid kinase. Nat Cell Biol 15:741–750. https://doi.org/10.1038/ncb2757

Santos MSCD, Dorna MDS, Costa AF, et al (2026) Creatine supplementation on fatigue related to post-COVID-19 condition—fatigue study: a randomized controlled trial. Front Nutr 13:1731306. https://doi.org/10.3389/fnut.2026.1731306

Shahbaz S, Osman M, Syed H, et al (2025) Integrated immune, hormonal, and transcriptomic profiling reveals sex-specific dysregulation in long COVID patients with ME/CFS. Cell Reports Medicine 6:102449. https://doi.org/10.1016/j.xcrm.2025.102449

Shang C, Liu Z, Zhu Y, et al (2022) SARS-CoV-2 Causes Mitochondrial Dysfunction and Mitophagy Impairment. Front Microbiol 12:780768. https://doi.org/10.3389/fmicb.2021.780768

Slama Schwok A, Henri J (2024) Long Neuro-COVID-19: Current Mechanistic Views and Therapeutic Perspectives. Biomolecules 14:1081. https://doi.org/10.3390/biom14091081

Song M, Liu X, Shen W, et al (2024) IFN-γ decreases PD-1 in T lymphocytes from convalescent COVID-19 patients via the AKT/GSK3β signaling pathway. Sci Rep 14:5038. https://doi.org/10.1038/s41598-024-55191-6

Stawarski M, Stefaniuk M, Wlodarczyk J (2014) Matrix metalloproteinase-9 involvement in the structural plasticity of dendritic spines. Front Neuroanat 8:68. https://doi.org/10.3389/fnana.2014.00068

Stepanova G (2021) Biologia Futura: is ADAM 17 the reason for COVID-19 susceptibility in hyperglycemic and diabetic patients? BIOLOGIA FUTURA 72:291–297. https://doi.org/10.1007/s42977-021-00092-2

Szögi T, Borsos BN, Masic D, et al (2024) Novel biomarkers of mitochondrial dysfunction in Long COVID patients. GeroScience 47:2245–2261. https://doi.org/10.1007/s11357-024-01398-4

Talkington GM, Kolluru P, Gressett TE, et al (2024) Neurological sequelae of long COVID: a comprehensive review of diagnostic imaging, underlying mechanisms, and potential therapeutics. Front Neurol 15:1465787. https://doi.org/10.3389/fneur.2024.1465787

Tarakcioglu E, Genc B, Tufekci KU, Genc S (2025) Neonatal NLRP3 Inflammasome Activation Leads to Perineuronal Net Deficits in Early Adulthood. Dev Neurobiol 85:e22986. https://doi.org/10.1002/dneu.22986

Thakkar R, Sareddy GR, Zhang Q, et al (2018) PELP 1: a key mediator of oestrogen signalling and actions in the brain. J Neuroendocrinology 30:e12484. https://doi.org/10.1111/jne.12484

Theoharides TC, Kempuraj D (2023) Role of SARS-CoV-2 Spike-Protein-Induced Activation of Microglia and Mast Cells in the Pathogenesis of Neuro-COVID. Cells 12:688. https://doi.org/10.3390/cells12050688

Trevino TN, Almousawi AA, Robinson KF, et al (2024) Caveolin-1 mediates blood-brain barrier permeability, neuroinflammation, and cognitive impairment in SARS-CoV-2 infection. J Neuroimmunol 388:578309. https://doi.org/10.1016/j.jneuroim.2024.578309

Tsilioni I, Theoharides TC (2023) Recombinant SARS-CoV-2 Spike Protein and Its Receptor Binding Domain Stimulate Release of Different Pro-Inflammatory Mediators via Activation of Distinct Receptors on Human Microglia Cells. Mol Neurobiol 60:6704–6714. https://doi.org/10.1007/s12035-023-03493-7

Ueland T, Holter JC, Holten AR, et al (2020) Distinct and early increase in circulating MMP-9 in COVID-19 patients with respiratory failure. J Infect 81:e41–e43. https://doi.org/10.1016/j.jinf.2020.06.061

Usai C, Gibbons JM, Pade C, et al (2022) The β-NGF/TrkA Signalling Pathway Is Associated With the Production of Anti-Nucleoprotein IgG in Convalescent COVID-19. Front Immunol 12:813300. https://doi.org/10.3389/fimmu.2021.813300

Valenzuela R, Rodriguez-Perez AI, Costa-Besada MA, et al (2021) An ACE2/Mas-related receptor MrgE axis in dopaminergic neuron mitochondria. Redox Biology 46:102078. https://doi.org/10.1016/j.redox.2021.102078

Wang Y, Schughart K, Pelaia TM, et al (2023) Pathway and Network Analyses Identify Growth Factor Signaling and MMP9 as Potential Mediators of Mitochondrial Dysfunction in Severe COVID-19. IJMS 24:2524. https://doi.org/10.3390/ijms24032524

Wolosowicz M, Prokopiuk S, Kaminski TW (2025) Matrix Metalloproteinase-9 (MMP-9) as a Therapeutic Target: Insights into Molecular Pathways and Clinical Applications. Pharmaceutics 17:1425. https://doi.org/10.3390/pharmaceutics17111425

Wunderle M, Ribeiro A, Lethen I, et al (2026) Serum NfL and GFAP in post-COVID syndrome: minimal evidence of CNS injury after adjusting for confounders. Front Cell Neurosci 20:1750121. https://doi.org/10.3389/fncel.2026.1750121

Xia Q-D, Xun Y, Lu J-L, et al (2020) Network pharmacology and molecular docking analyses on Lianhua Qingwen capsule indicate Akt1 is a potential target to treat and prevent COVID-19. Cell Prolif 53:e12949. https://doi.org/10.1111/cpr.12949

Yen J-H, Kocieda VP, Jing H, Ganea D (2011) Prostaglandin E2 induces matrix metalloproteinase 9 expression in dendritic cells through two independent signaling pathways leading to activator protein 1 (AP-1) activation. J Biol Chem 286:38913–38923. https://doi.org/10.1074/jbc.M111.252932

Zhang L, Zhou L, Bao L, et al (2021) SARS-CoV-2 crosses the blood-brain barrier accompanied with basement membrane disruption without tight junctions alteration. Signal Transduct Target Ther 6:337. https://doi.org/10.1038/s41392-021-00719-9

Zhang Q, Dong J, Yu Z (2020) Pleiotropic use of Statins as non-lipid-lowering drugs. Int J Biol Sci 16:2704–2711. https://doi.org/10.7150/ijbs.42965

Zhang X, Tang N, Hadden TJ, Rishi AK (2011) Akt, FoxO and regulation of apoptosis. Biochimica et Biophysica Acta (BBA) - Molecular Cell Research 1813:1978–1986. https://doi.org/10.1016/j.bbamcr.2011.03.010

**Table 1: Abbreviations used in the manuscript.** Gene, protein, pathway, and general abbreviations used in “The AKT1-MMP9 self-reinforcing pathological loop in neurological Long COVID,” with full names and the manuscript section(s) in which each first appears or is used.

| Abbreviation | Full name | Section(s) present |
| --- | --- | --- |
| **AKT1** | AKT Serine/Threonine Kinase 1 (Protein Kinase B alpha, PKBα) | Abstract, 1.3, 1.6, 2.1, 2.2, 2.4, 3, 4.1, 4.3, 5 |
| **MMP9** | Matrix Metalloproteinase-9 | Abstract, 1.2, 1.4, 1.5, 1.6, 2.1, 2.2, 2.3, 2.4, 3, 4.1, 4.2, 4.3, 5 |
| **LC** | Long COVID (neurological Long COVID) | Abstract, 1.1, 1.2, 1.3, 1.4, 1.6, 2.1, 2.2, 2.3, 2.4, 3, 4.3, 5 |
| **BBB** | Blood–Brain Barrier | Abstract, 1.2, 1.4, 1.6, 2.1, 2.3, 2.4, 3, 4.3, 5 |
| **CNS** | Central Nervous System | Abstract, 1.2, 1.4, 1.6, 2.3, 2.4, 5 |
| **PBMC** | Peripheral Blood Mononuclear Cell | Abstract, 3 |
| **PI3K** | Phosphoinositide 3-Kinase | 1.3, 1.5, 2.1, 2.2, 2.3, 2.4, 3, 4.1, 4.2, 4.3 |
| **AKT/Akt** | AKT (Protein Kinase B, general) | 1.2, 1.3, 1.5, 2.1, 2.2, 2.3, 2.4, 3, 4.1, 4.2, 4.3 |
| **mTOR** | Mechanistic Target of Rapamycin | 1.3, 1.4, 2.1, 2.2, 2.3, 2.4, 3, 4.1, 4.2, 4.3 |
| **IL-6** | Interleukin-6 | 1.2, 1.3, 1.4, 2.1, 2.3, 4.1 |
| **JAK-STAT** | Janus Kinase-Signal Transducer and Activator of Transcription | 1.3, 4.1 |
| **NF-kB** | Nuclear Factor kappa B | 1.2, 1.3, 1.4, 1.5, 2.1, 2.2, 2.3, 2.4, 3, 4.1, 4.2 |
| **ACE2** | Angiotensin-Converting Enzyme 2 | 1.1, 1.2, 1.4, 2.1, 2.3, 2.4 |
| **TMPRSS2** | Transmembrane Serine Protease 2 | 1.1 |
| **TLR4** | Toll-like Receptor 4 | 1.2, 1.4, 2.1 |
| **IFN–JAK–STAT** | Interferon–Janus Kinase–Signal Transducer and Activator of Transcription | 1.2 |
| **PD-1** | Programmed Cell Death Protein 1 | 1.2 |
| **GSK3b** | Glycogen Synthase Kinase 3 beta | 1.2, 2.1 |
| **CRP** | C-Reactive Protein | 1.2, 2.3 |
| **LAMP3** | Lysosome-Associated Membrane Glycoprotein 3 | 1.2 |
| **CKAP4** | Cytoskeleton Associated Protein 4 | 1.2 |
| **KRT19** | Keratin 19 | 1.2 |
| **GFAP** | Glial Fibrillary Acidic Protein | 1.2 |
| **NfL** | Neurofilament Light chain | 1.2 |
| **HIF-1a** | Hypoxia-Inducible Factor 1-alpha | 1.3, 2.1, 2.2, 2.3 |
| **MAPK** | Mitogen-Activated Protein Kinase | 1.3, 2.3 |
| **TIMP1** | Tissue Inhibitor of Metalloproteinase 1 | 1.4, 2.3 |
| **TLR9** | Toll-like Receptor 9 | 1.4, 1.5, 2.3, 2.4 |
| **TNF** | Tumor Necrosis Factor | 1.4, 2.3 |
| **IL-1b** | Interleukin-1 beta | 1.4, 2.1, 2.2, 2.3, 2.4 |
| **CXCL8** | C-X-C Motif Chemokine Ligand 8 | 1.4, 2.1 |
| **IL-18** | Interleukin-18 | 1.4, 2.1, 2.3 |
| **S100B** | S100 Calcium-Binding Protein B | 1.4, 2.3 |
| **AP-1/AP1** | Activator Protein 1 | 1.4, 1.5, 2.3, 2.4, 4.1, 4.2 |
| **NLRP3** | NOD-like Receptor Family Pyrin Domain Containing 3 | 2.1, 2.2, 2.3 |
| **AIM2** | Absent In Melanoma 2 | 2.1 |
| **MAVS** | Mitochondrial Antiviral Signaling protein | 2.1, 2.3 |
| **TRAF3** | TNF Receptor-Associated Factor 3 | 2.1, 2.3 |
| **TBK1** | TANK-Binding Kinase 1 | 2.1, 2.3 |

| Abbreviation | Full name | Section(s) present |
| --- | --- | --- |
| **IRF3** | Interferon Regulatory Factor 3 | 2.1, 2.3, 2.4 |
| **TRAF6** | TNF Receptor-Associated Factor 6 | 2.1, 2.3 |
| **IFN-I** | Type I Interferon | 2.1 |
| **NSP13** | Non-Structural Protein 13 | 2.1 |
| **TOM70** | Translocase of Outer Mitochondrial membrane 70 | 2.1, 2.3 |
| **HSP90** | Heat Shock Protein 90 | 2.1 |
| **IFNAR1** | Interferon-alpha Receptor subunit 1 | 2.1 |
| **IKK** | Inhibitor of kB Kinase | 2.1 |
| **IkBa** | Inhibitor of kappa B alpha | 2.1 |
| **CXCL1** | C-X-C Motif Chemokine Ligand 1 | 2.1 |
| **CCL2** | C-C Motif Chemokine Ligand 2 | 2.1 |
| **mTORC1** | Mechanistic Target of Rapamycin Complex 1 | 2.1, 2.3 |
| **mTORC2** | Mechanistic Target of Rapamycin Complex 2 | 2.1 |
| **PI3Kd** | Phosphoinositide 3-Kinase delta | 2.1 |
| **S6K1** | Ribosomal S6 Kinase 1 | 2.1 |
| **4E-BP1** | Eukaryotic Translation Initiation Factor 4E-Binding Protein 1 | 2.1 |
| **APOE** | Apolipoprotein E | 2.1 |
| **SPP1** | Secreted Phosphoprotein 1 | 2.1 |
| **CTSB** | Cathepsin B | 2.1 |
| **CXCL12** | C-X-C Motif Chemokine Ligand 12 | 2.1 |
| **Ang-II** | Angiotensin II | 2.1, 2.3 |
| **AT1R** | Angiotensin II Type-1 Receptor | 2.1 |
| **NOX4** | NADPH Oxidase 4 | 2.1 |
| **NRP1** | Neuropilin-1 | 2.1, 2.3 |
| **P2Y6R** | G-protein-coupled P2Y6 Purinoceptor | 2.1 |
| **ADAM17** | A Disintegrin And Metalloproteinase 17 | 2.1 |
| **HB-EGF** | Heparin-Binding Epidermal Growth Factor | 2.1 |
| **EGFR** | Epidermal Growth Factor Receptor | 1.5, 2.1 |
| **PIP3** | Phosphatidylinositol (3,4,5)-Trisphosphate | 2.1 |
| **PTEN** | Phosphatase and Tensin homolog | 2.1, 4.1 |
| **MPO** | Myeloperoxidase | 2.1 |
| **TRPM4** | Transient Receptor Potential Melastatin 4 | 2.1 |
| **PI3Kg** | Phosphoinositide 3-Kinase gamma | 2.1 |
| **JAK/STAT3** | Janus Kinase/Signal Transducer and Activator of Transcription 3 | 2.1 |
| **ESR1** | Estrogen Receptor 1 | 2.1 |
| **PELP1** | Proline, Glutamate and Leucine-rich Protein 1 | 2.1 |
| **Src** | Proto-oncogene Tyrosine-Protein Kinase Src | 2.1, 2.3, 2.4 |
| **NGF** | Nerve Growth Factor | 2.1 |
| **BDNF** | Brain-Derived Neurotrophic Factor | 2.1 |
| **TGF-b** | Transforming Growth Factor beta | 2.1 |
| **IL-10** | Interleukin-10 | 2.1 |
| **Trk** | Tropomyosin Receptor Kinase | 2.1 |
| **BAD** | Bcl-2-Associated Death promoter | 2.1 |
| **FoxO** | Forkhead box O | 2.1 |
| **TrkB** | Tropomyosin Receptor Kinase B | 2.1 |
| **TrkA** | Tropomyosin Receptor Kinase A | 1.5, 2.1 |
| **proBDNF** | Precursor of Brain-Derived Neurotrophic Factor | 2.1 |
| **SKP2** | S-Phase Kinase-Associated Protein 2 | 2.2 |
| **BECN1** | Beclin-1 | 2.1, 2.2, 4.2 |
| **AMPK** | AMP-Activated Protein Kinase | 2.2, 4.2 |
| **ULK1** | Unc-51 Like Autophagy Activating Kinase 1 | 2.2, 4.2 |
| **ORF7a** | Open Reading Frame 7a (SARS-CoV-2 accessory protein) | 2.2 |
| **SNAP29** | Synaptosome-Associated Protein 29 | 2.2 |
| **LC3-II** | Microtubule-Associated Protein Light Chain 3-II | 2.2, 2.3 |
| **ATG4B** | Autophagy-Related 4B Cysteine Peptidase | 2.2, 2.3 |

| Abbreviation | Full name | Section(s) present |
| --- | --- | --- |
| **p62** | Sequestosome-1 (selective autophagy receptor) | 2.2, 2.3 |
| **PNN** | Perineuronal Nets | 2.2 |
| **ORF3a** | Open Reading Frame 3a (SARS-CoV-2 accessory protein) | 2.1, 2.3 |
| **ORF9b** | Open Reading Frame 9b (SARS-CoV-2 accessory protein) | 2.1, 2.3 |
| **NSP4/6** | Non-Structural Protein 4/6 | 2.1, 2.3 |
| **PGC-1a** | Peroxisome Proliferator-Activated Receptor Gamma Coactivator 1-alpha | 2.3 |
| **VDAC1** | Voltage-Dependent Anion Channel 1 | 2.3 |
| **Nrf2** | Nuclear factor erythroid 2-related factor 2 | 2.3, 4.2 |
| **OXPHOS** | Oxidative Phosphorylation | 2.3 |
| **DRP1** | Dynamin-Related Protein 1 | 2.3 |
| **MTFP1** | Mitochondrial Fission Process 1 | 2.3 |
| **SOCS6** | Suppressor of Cytokine Signaling 6 | 2.3 |
| **MFN2** | Mitofusin-2 | 2.3 |
| **MFN1** | Mitofusin-1 | 2.3 |
| **BOK** | Bcl-2-Related Ovarian Killer protein | 2.3 |
| **PDK1** | 3-Phosphoinositide-Dependent Protein Kinase 1 | 2.3 |
| **PINK1** | PTEN-Induced Kinase 1 | 2.3 |
| **Parkin** | E3 Ubiquitin Ligase Parkin | 2.3 |
| **cGAS** | Cyclic GMP-AMP Synthase | 2.3, 2.4 |
| **STING** | Stimulator of Interferon Genes | 2.3, 2.4 |
| **VEGF** | Vascular Endothelial Growth Factor | 2.3, 2.4 |
| **NOX2** | NADPH Oxidase 2 | 2.3, 2.4 |
| **MMP2** | Matrix Metalloproteinase-2 | 2.3 |
| **ERLIN1/2** | ER Lipid Raft Proteins 1/2 | 2.3 |
| **mPTP** | Mitochondrial Permeability Transition Pore | 2.3 |
| **HO-1** | Heme Oxygenase-1 | 2.3 |
| **CoQ10** | Coenzyme Q10 | 2.3, 4.2 |
| **PRDX3** | Peroxiredoxin 3 | 2.3 |
| **SOD1** | Superoxide Dismutase 1 | 2.3 |
| **NDUFV** | NADH:Ubiquinone Oxidoreductase Subunit V (ETC Complex I) | 2.3 |
| **NDUFA9** | NADH:Ubiquinone Oxidoreductase Subunit A9 (ETC Complex I) | 2.3 |
| **SDHA** | Succinate Dehydrogenase Complex Flavoprotein Subunit A (ETC Complex II) | 2.3 |
| **UQCRC2** | Ubiquinol-Cytochrome C Reductase Core Protein 2 (ETC Complex III) | 2.3 |
| **COX4I1** | Cytochrome C Oxidase Subunit 4I1 (ETC Complex IV) | 2.3 |
| **ATP5F1A** | ATP Synthase F1 Subunit Alpha | 2.3 |
| **JNK, JNK1/2** | c-Jun N-terminal Kinase (isoforms 1/2) | 2.1, 2.3 |
| **p38** | p38 Mitogen-Activated Protein Kinase | 2.3 |
| **IGF1** | Insulin-like Growth Factor 1 | 2.3 |
| **HGF** | Hepatocyte Growth Factor | 2.3 |
| **MCT1/2** | Monocarboxylate Transporter 1/2 | 2.3 |
| **MCU** | Mitochondrial Ca2+ Uniporter | 2.3 |
| **NCLX** | Mitochondrial Na+/Ca2+ Exchanger | 2.3 |
| **MrgE** | Mas-Related G-Protein Coupled Receptor E | 2.3 |
| **Rab5** | Ras-related Protein Rab-5 | 2.3, 2.4 |
| **PTX3** | Pentraxin 3 | 2.3 |
| **FGF2** | Fibroblast Growth Factor-2 | 2.3 |
| **RELB** | v-Rel Reticuloendotheliosis Viral Oncogene Homolog B | 2.3, 2.4 |
| **ZO-1** | Zonula Occludens-1 | 1.4, 2.3 |
| **NFKB2** | Nuclear Factor Kappa B Subunit 2 | 2.4 |
| **Mpro** | Main Protease (SARS-CoV-2) | 2.4 |
| **NEMO** | NF-kB Essential Modulator | 2.4 |
| **PGE2** | Prostaglandin E2 | 2.3 |
| **COX-2** | Cyclooxygenase-2 | 2.3 |

| Abbreviation | Full name | Section(s) present |
| --- | --- | --- |
| **PAI-1** | Plasminogen Activator Inhibitor-1 | 2.3 |
| **GALR1** | Galanin Receptor 1 | 2.3 |
| **NSE** | Neuron-Specific Enolase | 2.3 |
| **EP2/4** | Prostaglandin E Receptor 2/4 | 2.3 |
| **PKA** | Protein Kinase A | 2.3 |
| **ERK** | Extracellular signal-Regulated Kinase | 2.1, 2.3, 2.4 |
| **STAT3** | Signal Transducer and Activator of Transcription 3 | 2.1, 2.3, 3 |
| **JAK2** | Janus Kinase 2 | 2.3 |
| **HMG-CoA reductase** | 3-Hydroxy-3-Methylglutaryl-Coenzyme A Reductase | 4.1 |
| **RhoA** | Ras Homolog Family Member A | 1.2, 4.1 |
| **EVs** | Extracellular Vesicles | 1.2, 1.3, 2.1, 2.3, 4.3, 5 |
| **CD8** | Cluster of Differentiation 8 | 1.2 |
| **ECM** | Extracellular Matrix | 1.5, 1.6, 2.2, 2.3, 2.4 |
| **Neu-1** | Neuraminidase 1 (sialidase) | 1.5 |
| **RTKs** | Receptor Tyrosine Kinases | 1.5 |
| **TLRs** | Toll-like Receptors | 1.5 |
| **ROS** | Reactive Oxygen Species | 2.1, 2.2, 2.3, 2.4, 4.2 |
| **mtROS/mROS** | Mitochondrial Reactive Oxygen Species | 2.1, 2.3 |
| **mtDNA** | Mitochondrial DNA | 2.1, 2.2, 2.3, 2.4 |
| **ATP** | Adenosine Triphosphate | 2.1, 2.3 |
| **DAMPs** | Damage-Associated Molecular Patterns | 2.1 |
| **PAMPs** | Pathogen-Associated Molecular Patterns | 2.1 |
| **RAS** | Renin-Angiotensin System | 2.1 |
| **NO** | Nitric Oxide | 2.1 |
| **NOS** | Nitric Oxide Synthase | 2.1 |
| **eNOS** | Endothelial Nitric Oxide Synthase | 2.1 |
| **UDP** | Uridine Diphosphate | 2.1 |
| **S1** | Spike Protein Subunit S1 | 2.1, 2.3, 3 |
| **CD14** | Cluster of Differentiation 14 | 2.1 |
| **CD16** | Cluster of Differentiation 16 | 2.1 |
| **CD26** | Cluster of Differentiation 26 (Dipeptidyl Peptidase-4) | 2.1 |
| **P2X7** | P2X Purinoceptor 7 | 2.1 |
| **E-NTPDase1/2** | Ectonucleoside Triphosphate Diphosphohydrolase 1/2 | 2.1 |
| **ADA1** | Adenosine Deaminase 1 | 2.1 |
| **IL-4** | Interleukin-4 | 2.1 |
| **MEK1/2** | Mitogen-Activated Protein Kinase Kinase 1/2 | 2.1 |
| **CRAF** | RAF Proto-oncogene Serine/Threonine-Protein Kinase (C-Raf) | 2.1 |
| **ESRs** | Estrogen Receptors | 2.1 |
| **B1/B2** | Bradykinin B1/B2 Receptors | 2.1 |
| **ccf-mtDNA** | Circulating Cell-Free Mitochondrial DNA | 2.2, 2.3 |
| **NET** | Neutrophil Extracellular Trap | 2.2 |
| **ALS** | Amyotrophic Lateral Sclerosis | 2.2 |
| **ETC** | Electron Transport Chain | 2.3 |
| **MAMs** | Mitochondria-Associated Membranes (ER–mitochondria contact sites) | 2.3 |
| **ER** | Endoplasmic Reticulum | 2.3 |
| **AVP** | Arginine Vasopressin | 2.3 |
| **cAMP** | Cyclic Adenosine Monophosphate | 2.3 |
| **GABA** | Gamma-Aminobutyric Acid | 2.3 |
| **TOM20** | Translocase of Outer Mitochondrial membrane 20 | 2.3 |
| **MOTS-c** | Mitochondrial Open Reading Frame of the 12S rRNA type-c | 2.3 |
| **RIG-I** | Retinoic Acid-Inducible Gene I | 2.3 |
| **B2R** | Bradykinin B2 Receptor | 2.3 |
| **MTATP6** | Mitochondrially Encoded ATP Synthase Membrane Subunit 6 | 2.3 |
| **MTCYTB** | Mitochondrially Encoded Cytochrome B | 2.3 |

| Abbreviation | Full name | Section(s) present |
| --- | --- | --- |
| **MTND1-5** | Mitochondrially Encoded NADH:Ubiquinone Oxidoreductase Core Subunits 1–5 | 2.3 |
| **NSP2** | Non-Structural Protein 2 | 2.3 |
| **GSVA** | Gene Set Variation Analysis | 3 |
| **ROCK** | Rho-Associated Coiled-Coil containing protein Kinase | 4.1 |
| **NAC** | N-Acetylcysteine | 4.2 |
| **siRNA** | Small Interfering RNA | 4.3 |

# Supplementary File S1:

## A. Rationale for selection of ‘AKT1 Core’, ‘AKT1 Inflammation’ and ‘BBB MMP9’ module genes

### 1. ‘AKT1 Core’ Module

The ‘AKT1 Core’ module was designed to represent the main PI3K/AKT/mTOR signaling network inside cells, which controls cell survival, metabolism, and immune responses. While the main text focuses on *AKT1*, *GSK3B*, and mTOR, it is important to include *PIK3CA*, *PIK3CB*, *RPTOR*, *RHEB*, *TSC1*, *TSC2*, *FOXO1*, and *FOXO3* to fully cover the signaling pathway from the cell membrane to gene transcription. The process starts when the PI3K subunits p110α (PIK3CA) or p110β (PIK3CB) produce PIP3, which brings *AKT1* to the plasma membrane for dual phosphorylation (Vanhaesebroeck et al. 2012). Once active, AKT1 phosphorylates *GSK3B*, making it inactive, and also phosphorylates *TSC2*, which disrupts the TSC1 and *TSC2* complex (Inoki et al. 2002; Manning and Toker 2017). This step frees the small GTPase *RHEB* from GAP-mediated inhibition, so GTP-bound *RHEB* can activate mTORC1 through its scaffold *RPTOR* (Tee et al. 2002; Laplante and Sabatini 2012). At the same time, *AKT1* phosphorylates the Forkhead Box O transcription factors *FOXO1* and *FOXO3*, keeping them in the cytoplasm by binding to 14-3-3 proteins and preventing them from turning on pro-apoptotic genes (Brunet et al. 1999; Tzivion et al. 2011). These core proteins usually do not appear as LC differentially expressed genes (DEGs) (Greene et al. 2024) because their activity depends on rapid post-translational phosphorylation rather than new gene transcription. By including both non-DEG regulators (*PIK3CA/B*, *TSC1/2*, *RHEB*, *RPTOR*, *FOXO1/3*) and the main hubs (*AKT1*, *GSK3B*, *MTOR*), Gene Set Variation Analysis (GSVA) (Hänzelmann et al. 2013) can detect subtle, coordinated changes across the signaling pathway.

### 2. ‘AKT1 Inflammation’ Module

The ‘AKT1 Inflammation’ module focuses on the downstream gene expression and strong inflammatory response caused by overactive AKT signaling. In addition to the main cytokines listed in the main text (*IL6*, *TNF*, *STAT3*, *CCL2*, *NFKB1/RELA*), it is important to also include CXCL10 and CCL5 to fully capture AKT-driven inflammation. AKT1 signaling activates the IκB kinase (IKK) complex, which leads to the breakdown of IκB and moves the main NF-κB complex, made up of *NFKB1* (p50) and *RELA* (p65), into the nucleus (Hayden and Ghosh 2008; Dan et al. 2008). Inside the nucleus, *NF-κB* works with STAT3 to turn on key proinflammatory cytokines (*IL6*, *TNF*) and chemokines (*CCL2*, *CCL5*, *CXCL10*) (Grivennikov and Karin 2010; Fan et al. 2013). The main transcription factors (*NFKB1*, *RELA*, *STAT3*) act as non-DEG regulators that are already present in the cytoplasm and are activated by post-translational changes, not by new mRNA production. In contrast, the downstream effectors (*IL6*, *TNF*, *CCL2*, *CCL5*, *CXCL10*) are dynamic DEGs (Greene et al. 2024) that indicate active inflammation. Secreted *IL-6* feeds back through *STAT3* and *PI3K/AKT*, creating a loop that keeps recruiting immune cells across activated blood vessel walls (Zegeye et al. 2018). Including both non-DEG regulators and dynamic DEG effectors in this module helps GSVA (Hänzelmann et al. 2013) accurately measure hyperinflammatory signaling.

### 3. ‘BBB MMP9’ Module

The ‘BBB MMP9’ module was created to model how enzymes remodel the extracellular matrix, disrupt tight junctions, and affect blood vessel adhesion during blood–brain barrier (BBB) breakdown. In addition to the main markers (*MMP9*, *TIMP1*, *COL4A1*, *COL4A2*, *CLDN5*, *OCLN*), adding *LAMA4*, *LAMB1*, *PECAM1*, *VCAM1*, and *ICAM1* gives a more complete picture of neurovascular unit health and white blood cell movement. Matrix metalloproteinase-9 (*MMP9*) breaks down key basement membrane proteins, such as Collagen IV alpha chains (COL4A1, COL4A2) and laminin isoforms (LAMA4, LAMB1), as well as tight-junction proteins CLDN5 (Claudin-5) and OCLN (Occludin), increasing blood vessel permeability (Rosenberg 2012; Rempe et al. 2016). Tissue inhibitor of metalloproteinases-1 (*TIMP1*) is the natural counterpart to MMP9 and helps keep the balance needed to model tissue disruption. Although the structural barrier proteins (COL4A1/2, LAMA4, LAMB1, CLDN5, OCLN) are non-DEGs in blood transcriptomic data (Greene et al. 2024) because of their cell-type-specific expression, enzyme-driven basement membrane breakdown and local inflammatory cytokines (TNF, IL6) stress the endothelium. This stress leads to the expression and release of vascular adhesion molecules (*VCAM1*, *ICAM1*, *PECAM1*) and von Willebrand Factor (*VWF*), which are dynamic DEGs (Greene et al. 2024) that show white blood cell docking and movement across the vessel wall (Springer 1994; Kawecki et al. 2017). Including both non-DEG structural proteins and dynamic DEG vascular markers helps GSVA (Hänzelmann et al. 2013) model neurovascular damage and barrier dysfunction.

## B. Experimental Setup and Analytical Workflow

We established the transcriptomic framework using the normalized TPM expression matrix (GRCh38.p13; GSE251849_norm_counts_TPM) of peripheral blood mononuclear cells (PBMCs) from the public dataset GSE251849 (Greene et al. 2024), comprising 7 healthy controls (GSM7989054–GSM7989060) and 5 individuals with Long COVID (LC) and brain fog (GSM7989067, GSM7989073–GSM7989076) (total $N = 12$). We mapped gene identifiers to official gene symbols using the NCBI GRCh38.p13 annotation, removed genes without a symbol, and averaged expression values for duplicated symbols. Custom gene set signatures were constructed for the three target functional modules from genes whose expression was available in this dataset (**Figure 2a**): **‘AKT1 Core’:** 11 genes (*AKT1*, *PIK3CA*, *PIK3CB*, *MTOR*, *RPTOR*, *RHEB*, *TSC1*, *TSC2*, *FOXO1*, *FOXO3*, *GSK3B*); **‘AKT1 Inflammation’:** 8 genes (*NFKB1*, *RELA*, *IL6*, *TNF*, *STAT3*, *CXCL10*, *CCL2*, *CCL5*); **‘BBB MMP9’:** 12 genes (*MMP9*, *TIMP1*, *COL4A1*, *COL4A2*, *LAMA4*, *LAMB1*, *CLDN5*, *OCLN*, *VWF*, *PECAM1*, *VCAM1*, *ICAM1*).

We used the GSVA package (v2.6.3) in R (*gsvaParam*) (Hänzelmann et al. 2013) to estimate the relative expression ranks of these gene signatures in each sample compared to all other genes, using kernel-based estimation of the empirical cumulative distribution of gene expression. GSVA is unsupervised and was run independently of phenotypic labels. This approach produced one continuous GSVA enrichment score per module for each sample (3 scores $\times$ 12 samples), which measured the relative activation state of each module in both the control and LC groups. GSVA was run on the TPM matrix with default settings (kcdf = ‘auto’, which selected Gaussian kernels).

## C. Between-Group Comparison of Module Scores

We tested differences in GSVA scores between healthy controls ($N = 7$) and LC with brain fog ($N = 5$) for each module using the two-sided Wilcoxon rank-sum (Mann–Whitney U) test, a non-parametric test suited to small samples. None of the modules differed significantly between groups (**Table S1**; **Figure 2b**). We therefore did not use between-group differences to build the correlation analysis below, which was performed on pooled samples.

**Table S1.** Wilcoxon rank-sum test of GSVA module scores, healthy controls ($\mathbf{N = 7}$) versus LC with brain fog ($\mathbf{N = 5}$).

| Module | W | p-value |
|---|---|---|
| ‘AKT1 Core’ | 16 | 0.8763 |
| ‘AKT1 Inflammation’ | 20 | 0.7551 |
| ‘BBB MMP9’ | 15 | 0.7551 |

## D. Inter-Module Correlation and Mechanistic Coupling

To evaluate functional cross-talk among these three signaling programs, Spearman rank correlation analyses were performed on the sample-wise GSVA enrichment scores. For each module pair, we computed the correlation coefficient ($\rho$) across all 12 samples pooled irrespective of clinical group ($n = 12$ pairs of scores per comparison), so the analysis captured co-variation across the full range of module activity. We chose a rank-based measure because it is robust to outliers and does not assume normally distributed scores, which cannot be verified with $n = 12$. Two-sided p-values were obtained with the *cor.test* function in R (method = ‘spearman’), which reports the S statistic; S is related to $\rho$ by $S = (n^3 - n)(1 - \rho)/6$ ($n = 12$; e.g., $S = 128$ corresponds to $\rho = 0.55$). Because the analysis is exploratory and the sample is small, we did not apply multiple-testing correction; correlations with nominal $p < 0.10$ were flagged as trend-level (asterisks in **Figure 2c**), and none reached the conventional threshold of $p < 0.05$. The two adjacent module pairs showed moderate positive trend-level correlations, whereas the non-adjacent pair (‘AKT1 Core’ versus ‘BBB MMP9’) was near zero (**Table S2**; **Figure 2c**):

**(i)** **‘AKT1 Core’ versus ‘AKT1 Inflammation’ ($\rho = 0.55$, $S = 128.0$, $p = 0.0666$):** A moderate positive, trend-level correlation between *‘AKT1 Core’* and *‘AKT1 Inflammation’* GSVA scores is consistent with upstream PI3K/AKT/mTOR signaling being coupled to downstream cytokine and chemokine production. Higher activity of the core post-translational cascade tended to accompany higher expression of downstream inflammatory effectors (*IL6*, *TNF*, *CCL2*, *CCL5*, *CXCL10*).

**(ii)** **‘AKT1 Inflammation’ versus ‘BBB MMP9’ ($\rho = 0.53$, $S = 134.0$, $p = 0.0793$):** A moderate positive, trend-level correlation between ‘*AKT1 Inflammation’* and ‘*BBB MMP9’* enrichment scores is consistent with a link between peripheral hyperinflammation and vascular barrier disruption. Inflammatory mediators (*IL-6*, *TNF-α*) are known to induce *MMP9* transcription and to upregulate endothelial activation markers (*VCAM1*, *ICAM1*, *VWF*).

**(iii)** **‘AKT1 Core’ versus ‘BBB MMP9’ ($\rho = -0.04$, $S = 298.0$, $p = 0.9037$):** In contrast, the direct correlation between ‘*AKT1 Core’* and ‘*BBB MMP9’* scores was near zero. Because Spearman correlation detects only monotonic association and the sample is small, this result does not exclude a direct relationship. However, the absence of a direct association, together with the two adjacent pairwise trends, is consistent with an indirect two-stage cascade rather than direct control of blood–brain barrier breakdown markers by upstream intracellular AKT1 signaling alone: AKT1 signaling first associates with downstream hyperinflammation (AKT1 Inflammation), which in turn associates with peripheral endothelial stress and neurovascular disruption markers (BBB MMP9) (**Figure 2d**).

**Table S2.** Spearman rank correlations between GSVA module scores ($n = 12$; healthy controls and LC with brain fog pooled).

| Module pair | $\rho$ | S statistic | p-value | Interpretation |
| --- | --- | --- | --- | --- |
| ‘AKT1 Core’ vs ‘AKT1 Inflammation’ | 0.55 | 128.0 | 0.0666 | Moderate positive, trend ($p < 0.10$) |
| ‘AKT1 Inflammation’ vs ‘BBB MMP9’ | 0.53 | 134.0 | 0.0793 | Moderate positive, trend ($p < 0.10$) |
| ‘AKT1 Core’ vs ‘BBB MMP9’ | −0.04 | 298.0 | 0.9037 | Negligible |

## E. Interpretation and limitations

These analyses are exploratory and hypothesis-generating. The sample is small ($N = 12$), correlations are trend-level and uncorrected for multiple testing, and bulk PBMC data cannot resolve the contributing cell types or reflect brain tissue directly. A formal mediation or partial-correlation analysis was not performed, so the proposed ‘AKT1 Core’ to ‘AKT1 Inflammation’ to ‘BBB MMP9’ ordering is inferred from the pattern of pairwise associations and the literature-based rationale above, rather than demonstrated statistically. The peripheral PBMC signature is therefore best viewed as a measurable proxy consistent with, but not proof of, the proposed neurovascular axis.

# References

Brunet A, Bonni A, Zigmond MJ, et al (1999) Akt promotes cell survival by phosphorylating and inhibiting a Forkhead transcription factor. Cell 96:857–868. https://doi.org/10.1016/s0092-8674(00)80595-4

Dan HC, Cooper MJ, Cogswell PC, et al (2008) Akt-dependent regulation of NF-{kappa}B is controlled by mTOR and Raptor in association with IKK. Genes Dev 22:1490–1500. https://doi.org/10.1101/gad.1662308

Fan Y, Mao R, Yang J (2013) NF-κB and STAT3 signaling pathways collaboratively link inflammation to cancer. Protein Cell 4:176–185. https://doi.org/10.1007/s13238-013-2084-3

Greene C, Connolly R, Brennan D, et al (2024) Blood–brain barrier disruption and sustained systemic inflammation in individuals with long COVID-associated cognitive impairment. Nat Neurosci 27:421–432. https://doi.org/10.1038/s41593-024-01576-9

Grivennikov SI, Karin M (2010) Dangerous liaisons: STAT3 and NF-kappaB collaboration and crosstalk in cancer. Cytokine Growth Factor Rev 21:11–19. https://doi.org/10.1016/j.cytogfr.2009.11.005

Hänzelmann S, Castelo R, Guinney J (2013) GSVA: gene set variation analysis for microarray and RNA-seq data. BMC Bioinformatics 14:7. https://doi.org/10.1186/1471-2105-14-7

Hayden MS, Ghosh S (2008) Shared principles in NF-kappaB signaling. Cell 132:344–362. https://doi.org/10.1016/j.cell.2008.01.020

Inoki K, Li Y, Zhu T, et al (2002) TSC2 is phosphorylated and inhibited by Akt and suppresses mTOR signalling. Nat Cell Biol 4:648–657. https://doi.org/10.1038/ncb839

Kawecki C, Lenting PJ, Denis CV (2017) von Willebrand factor and inflammation. Journal of Thrombosis and Haemostasis 15:1285–1294. https://doi.org/10.1111/jth.13696

Laplante M, Sabatini DM (2012) mTOR signaling in growth control and disease. Cell 149:274–293. https://doi.org/10.1016/j.cell.2012.03.017

Manning BD, Toker A (2017) AKT/PKB Signaling: Navigating the Network. Cell 169:381–405. https://doi.org/10.1016/j.cell.2017.04.001

Rempe RG, Hartz AM, Bauer B (2016) Matrix metalloproteinases in the brain and blood–brain barrier: Versatile breakers and makers. J Cereb Blood Flow Metab 36:1481–1507. https://doi.org/10.1177/0271678X16655551

Rosenberg GA (2012) Neurological diseases in relation to the blood-brain barrier. J Cereb Blood Flow Metab 32:1139–1151. https://doi.org/10.1038/jcbfm.2011.197

Springer TA (1994) Traffic signals for lymphocyte recirculation and leukocyte emigration: the multistep paradigm. Cell 76:301–314. https://doi.org/10.1016/0092-8674(94)90337-9

Tee AR, Fingar DC, Manning BD, et al (2002) Tuberous sclerosis complex-1 and -2 gene products function together to inhibit mammalian target of rapamycin (mTOR)-mediated downstream signaling. Proc Natl Acad Sci U S A 99:13571–13576. https://doi.org/10.1073/pnas.202476899

Tzivion G, Dobson M, Ramakrishnan G (2011) FoxO transcription factors; Regulation by AKT and 14-3-3 proteins. Biochim Biophys Acta 1813:1938–1945. https://doi.org/10.1016/j.bbamcr.2011.06.002

Vanhaesebroeck B, Stephens L, Hawkins P (2012) PI3K signalling: the path to discovery and understanding. Nat Rev Mol Cell Biol 13:195–203. https://doi.org/10.1038/nrm3290

Zegeye MM, Lindkvist M, Fälker K, et al (2018) Activation of the JAK/STAT3 and PI3K/AKT pathways are crucial for IL-6 trans-signaling-mediated pro-inflammatory response in human vascular endothelial cells. Cell Commun Signal 16:55. https://doi.org/10.1186/s12964-018-0268-4